\documentclass{article}

\usepackage{arxiv}

\usepackage[utf8]{inputenc}
\usepackage[T1]{fontenc}
\usepackage{amsmath}
\usepackage{amsfonts}
\usepackage{url}
\usepackage{booktabs}
\usepackage{nicefrac}
\usepackage{microtype}
\usepackage{graphicx}
\usepackage{caption}
\usepackage[numbers, square, sort&compress]{natbib}
\usepackage[table]{xcolor}
\usepackage{tabularx,ragged2e}
\usepackage{xltabular}
\usepackage{tikz}
\usetikzlibrary{arrows.meta}
\usepackage{etoolbox}

\usepackage{hyperref}
\usepackage{doi}
\usepackage[ruled,vlined,linesnumbered]{algorithm2e}
\usepackage[capitalise,noabbrev]{cleveref}

\newcommand{\PAIR}{\textsc{PAIR}}
\newcolumntype{Y}{>{\RaggedRight\arraybackslash}X}
\newcommand{\pctrl}[1]{\textcolor{orange!80!black}{#1}}
\newcommand{\pschema}[1]{{\frenchspacing\textcolor{blue!70!black}{\texttt{#1}}}}

\makeatletter
\patchcmd{\@maketitle}{\LARGE\sc}{\LARGE}{}{}
\makeatother

\title{PAIR: A Private Agentic Ideation Recommender}
\date{}

\usepackage{authblk}

\author[1,2,3]{Rafet Sifa\thanks{\texttt{Rafet.Sifa@iais.fraunhofer.de}, ORCID-ID: 0009-0004-6680-8210}}

\affil[1]{University of Bonn, Bonn, Germany}
\affil[2]{Lamarr-Institute for Machine Learning and Artificial Intelligence, Bonn, Germany}
\affil[3]{Fraunhofer IAIS, Sankt Augustin, Germany}

\renewcommand{\headeright}{}
\renewcommand{\undertitle}{}
\renewcommand{\shorttitle}{PAIR: A Private Agentic Ideation Recommender}

\hypersetup{
pdftitle={PAIR: A Private Agentic Ideation Recommender},
pdfsubject={cs.AI, cs.CL, cs.IR},
pdfauthor={Rafet Sifa},
pdfkeywords={scientific ideation, recommender systems, multi-agent systems, large language models, privacy, trustworthy AI, AI-assisted scientific discovery},
}

\begin{document}
\maketitle
\renewcommand{\thefootnote}{}\footnotetext{\copyright~2026 IEEE. Personal use of this material is permitted. Permission from IEEE must be obtained for all other uses, in any current or future media, including reprinting/republishing this material for advertising or promotional purposes, creating new collective works, for resale or redistribution to servers or lists, or reuse of any copyrighted component of this work in other works.}\renewcommand{\thefootnote}{\arabic{footnote}}\setcounter{footnote}{0}
\suppressfloats[t]
\begin{abstract}
Researchers face numerous choices as to which direction to pursue once a study is completed. Among these, the choice of the next research question plays an important role in turning a paper into a new contribution. However, while hosted large language models (LLMs) nowadays readily propose such directions, deriving them without exposing unpublished intermediate ideas still poses challenges to research groups. Addressing this challenge, we present \PAIR{}, a Private Agentic Ideation Recommender that keeps novelty-bearing intermediate ideas on a single local workstation. We discuss the steps from a single prompt to \PAIR{} and describe its finite-state design, in which local language models generate, critique, revise and ground candidate ideas, a leakage gate admits only their masked abstractions to an optional masked consultation and a local pairwise tournament selects the recommendation. Blind pairwise evaluations by three LLM judges on 59 papers from two domains reveal that \PAIR{} recommended research directions of higher judged overall merit than a generic single-prompt approach, a best-of-four sampling approach and an unmasked cloud workflow on the same paper text. The hosted model consulted by \PAIR{} never received a candidate idea but only masked abstractions approved by the leakage gate, whereas in the unmasked cloud workflow it generated, critiqued and synthesized every idea and exchanged about five times as many tokens, most of them for the public paper text.
\end{abstract}


\section{Introduction}\label{sec:introduction}

Recommender systems have become important tools of the trade wherever users navigate vast collections, from product portfolios to the scholarly literature, in which they point researchers to relevant papers and citations \cite{beel2016rprs,faerber2020citationrec}. Researchers, too, face numerous decisions beyond what to read, most prominently which question to pursue once a study is completed. A published paper typically states a research problem and reports how its authors investigated it, whereas a new contribution requires recognizing what remains uncertain, forming a nontrivial hypothesis and specifying how that hypothesis could be supported or rejected experimentally. Research groups are therefore interested in building AI-assisted tools that turn a completed paper into a well-specified next study. Deep research agents \cite{huang2025deep}, AI co-scientists \cite{gottweis2026coscientist} and end-to-end research automation \cite{lu2024aiscientist,lu2026aiscientist} have made such tools a realistic option, while a large-scale human study has examined whether large language models (LLMs) can generate novel research ideas \cite{si2025ideas}. In this work, we focus on recommending research directions, in particular, on deriving from a single source paper a falsifiable hypothesis, an implementable mechanism and a concrete first experiment that extend it. In order to be useful to a research group, such a direction should extend the source paper, i.e.\ it is neither so close to the paper that it repeats its experiments nor so far from it that the paper no longer grounds it. Whereas many agentic workflows carry out a research objective once it is supplied, we emphasize selecting the objective itself. This casts ideation as a generative recommendation problem \cite{li2024genrecsurvey} in which novelty and related beyond-accuracy objectives are central criteria \cite{kaminskas2016beyondaccuracy,beyondacc}. However, specifying such directions by hand requires a lot of domain analysis for every paper, which makes a purely manual approach highly impractical. Therefore, we mainly focus on agentic approaches in which several language models generate, critique and select candidate ideas in separate roles.

Developing such an ideation recommender poses a number of challenges. Primarily, due to the unpublished nature of its intermediate ideas, any such system has to treat its own candidate ideas as confidential and keep them on hardware that the research group controls. Every hypothesis, mechanism or experimental strategy that the system generates is a potential contribution that needs protection even when the source paper is already public. LLMs moreover pose privacy risks that range from inference beyond memorization to the extraction of training data \cite{staab2024beyond,mireshghallah2024confaide,extraction}. This means that sending the paper and every intermediate idea to a hosted model is not a viable option in our case, although literature-aware outside feedback is valuable for a promising idea. Secondly, the merit of a research direction has no simple label, since it depends on novelty, feasibility, methodological soundness and grounding in the source paper. LLM judges make broad pairwise comparisons possible \cite{llmjudge}, yet they are sensitive to presentation order \cite{wang2024notfair} and can favor their own generations \cite{panickssery2024self}. Our evaluation therefore calls for a randomized presentation order and for judges whose model families differ from those that generate the ideas. Also, a fair comparison has to give every system the same paper text and include a simpler approach that also draws several candidates and selects among them.

To address these challenges, we introduce the Private Agentic Ideation Recommender (\PAIR{}), a multi-agent framework that recommends a research direction for a completed paper and runs on a single workstation. Unlike conventional single-call generation, \PAIR{} organizes ideation as a finite-state machine (FSM) whose local model roles generate, critique, revise and ground a pool of candidate ideas. We motivate this design step by step from a single prompt, each component answering a limitation of the step before it. An explicit confidentiality boundary restricts external communication to masked abstractions that a leakage gate approves, so that a hosted, literature-aware reviewer can comment on the task of a candidate without reading the candidate itself. While the models generate the content and may propose such a consultation, deterministic checks enforce the gate verdict on what leaves the machine. Finally, \PAIR{} selects its recommendation through a local pairwise tournament that compares the resulting plans in the context of the source paper and in both presentation orders. In recommender terms, \PAIR{} generates, refines and ranks a candidate set and returns one research direction with an inspectable record of the objections to its final version.

We evaluated \PAIR{} on 59 papers from two domains, 30 from computation and language (cs.CL) and 29 from statistical methodology (stat.ME). Since \PAIR{} enforces its confidentiality boundary by construction, which we verify with deterministic checks and by measuring its exchange with the hosted model (Sections~\ref{sec:exposure} and~\ref{sec:confchecks}), our evaluation asks whether this constraint costs recommendation quality, for which every compared system read the same extracted paper text before a panel of three LLM judges compared the resulting recommendations blindly in pairs. In this work, we show that a privacy-first multi-agent framework can generate research directions with higher judged overall merit than generic single-prompt baselines under matched source-paper conditions. Our contributions are threefold. First, we introduce the \PAIR{} architecture, in which typed confidentiality levels, a leakage gate and guarded routing keep candidate ideas on the workstation, together with a formalization of its gate and local tournament. Next, we perform blind pairwise comparisons with the approaches that lead up to \PAIR{} and consider judged overall merit as our evaluation metric, since it implicitly weighs novelty against feasibility and grounding. Finally, we vary the candidate pool size and the revision limit, check what the masked consultation sends and measure its cloud communication against an unmasked cloud workflow.

\section{Related Work}\label{sec:related}

We group the previous work on LLM-assisted science by whether it generates research ideas or carries out a given research objective and complement it with work on privacy and on LLM judges.

\subsection{Research Ideation from Scientific Papers}

Previous work in the former group includes scientific inspiration machines optimized for novelty~\cite{wang2024scimon} and agents that generate research ideas iteratively from a core paper and the literature~\cite{baek2025researchagent}, while AI co-scientists aim to accelerate scientific discovery~\cite{gottweis2026coscientist}. In addition, a benchmark for research idea generation has been proposed in~\cite{guo2025ideabench}. The work from~\cite{si2025ideas} examines whether LLMs can generate novel research ideas in a large-scale human study with more than 100 NLP researchers. These works center on generating and assessing candidate hypotheses rather than on executing a given research objective.

Since \PAIR{} returns one research direction per paper, it also relates to recommender systems. Research-paper and citation recommenders suggest existing publications~\cite{beel2016rprs,faerber2020citationrec}, whereas recent work formulates recommendation as language processing~\cite{p5} and uses LLMs as zero-shot rankers~\cite{llmrank}, a pattern that we will also consider for our local tournament. Moving beyond ranking, the authors of~\cite{li2024genrecsurvey} survey LLM-based generative recommendation. The works from~\cite{beyondacc,kaminskas2016beyondaccuracy} evaluate recommenders by coverage and serendipity and analyze novelty and diversity as further objectives beyond accuracy. In this context, \PAIR{} recommends a research direction that does not yet exist, so that novelty enters its objective together with feasibility and grounding in the source paper.

\subsection{Agentic Scientific Workflows}

Systems that carry a research task further vary in how far their automation reaches. In~\cite{lu2024aiscientist}, the authors target fully automated, open-ended scientific discovery. Their later article~\cite{lu2026aiscientist} works towards the end-to-end automation of AI research, whereas the work from~\cite{huang2025deep} examines deep research agents systematically and outlines a roadmap.

Such workflows can draw on communicative agent societies~\cite{li2023camel}, multi-agent debate~\cite{du2024debate} and the deliberate exploration of intermediate thoughts~\cite{yao2023tot}. The documented limits of intrinsic self-correction and debate~\cite{huang2024selfcorrect} motivate feedback from a separate critic, which we will also consider for our framework. \PAIR{} orchestrates critique, revision and candidate selection for single-paper ideation under information-flow constraints, with a critic whose model family differs from the generator's and with routing proposals that deterministic guards can downgrade.

\subsection{Privacy in LLM-Assisted Research}

Turning our attention to privacy, we note that confidentiality concerns both the source material and the content generated from it. The authors of~\cite{staab2024beyond} show that LLMs can infer private information beyond memorization, even from anonymized text, while the work from~\cite{mireshghallah2024confaide} tests the privacy behavior of LLMs through contextual integrity theory. Similarly, the analysis in~\cite{extraction} demonstrates that training data can be extracted from LLMs, while the authors of~\cite{morris2023vec2text} show that text embeddings can reveal almost as much as the text itself. Formal notions such as differential privacy~\cite{dwork2006dp} define protection mathematically, whereas text anonymization offers practical protection for documents~\cite{pilan2022tab,biesner2022anonymization,deusser2025resourceefficient,deusser2025anonymizationsurvey} at a cost to LLM performance~\cite{deusser2026impact}.

In~\cite{papillon2025}, which is closest to our setting, the authors proposed an ensemble of internet-based and local language models to preserve privacy, in which a local model rewrites a user query that contains private information into a privacy-preserving prompt for the hosted model and composes the final response from its answer. Such hybrid designs rely on capable local inference, which has been reviewed for edge LLMs~\cite{zheng2025edgellm} and demonstrated by compact on-device models~\cite{chopra2025compact}. Recommender research has likewise studied federated~\cite{privrec} and on-device~\cite{ondevicerec} recommendation. \PAIR{} follows this practical line on a single workstation, where its candidate ideas and its final tournament stay local and only gate-approved masked abstractions reach the optional masked consultation.

\subsection{Evaluating Research Ideas with LLM Judges}

Finally, in~\cite{llmjudge}, the authors evaluated LLM judges in a large-scale fashion with MT-Bench and Chatbot Arena. Order and self-preference biases of such judges have been documented as well~\cite{wang2024notfair,panickssery2024self}. The authors of~\cite{han2025verdict} analyze judge capability through agreement with human annotators. For scientific text, LLMs have been built to review papers~\cite{idahl2025openreviewer,zhu2025deepreview} while LLM feedback on research papers has been analyzed at scale~\cite{liang2024feedback}. We therefore control the presentation order and separate generating from judging models in our local tournament and judge panel.

Our work differs from the previous work in three respects. First, we formulate ideation from a completed paper as a recommendation task in which \PAIR{} generates a pool of grounded candidate ideas and selects one research direction locally. Second, whereas the hybrid design of~\cite{papillon2025} protects the private information of a user query, we protect not only the input but also the content that \PAIR{} itself generates, i.e.\ its candidate ideas, with typed confidentiality levels and a leakage gate whose verdict deterministic guards enforce at identifiable locations, so that the hosted model serves only as an optional consultant and the recommendation is selected locally. Third, we evaluate \PAIR{} blindly under matched source-paper input and quantify the cloud communication of its masked consultation.

\section{The PAIR Framework}\label{sec:framework}

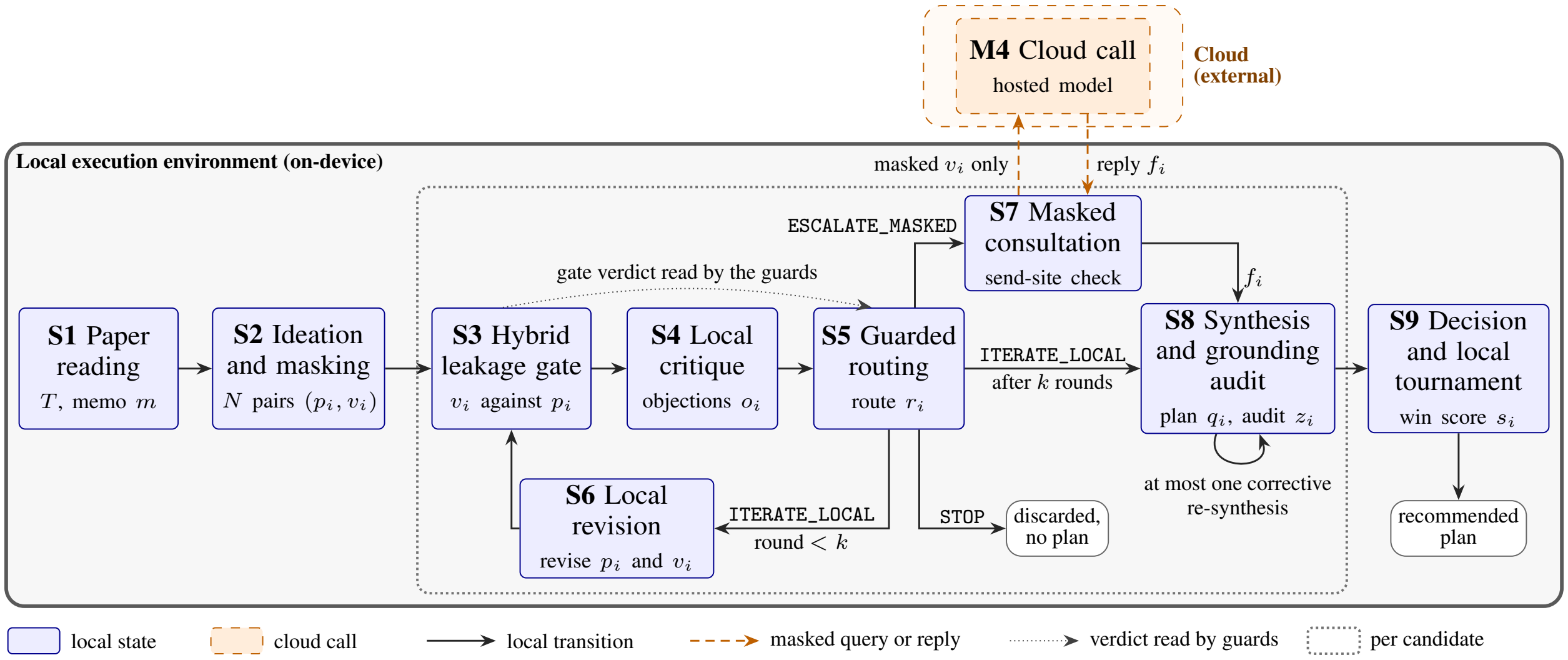
\begin{figure}[t]
\centering
\resizebox{\linewidth}{!}{\begin{tikzpicture}[
  font=\footnotesize,
  >={Stealth[length=1.8mm,width=1.4mm]},
  st/.style={draw=blue!55!black, fill=blue!7, rounded corners=2pt,
    align=center, text width=17mm, minimum height=14mm, inner sep=2pt,
    execute at begin node={\hyphenpenalty=10000\exhyphenpenalty=10000}},
  cl/.style={st, draw=orange!75!black, fill=orange!14, dashed,
    text width=21mm, minimum height=11mm},
  term/.style={draw=black!60, fill=white, rounded corners=5pt,
    align=center, inner sep=2.5pt, font=\scriptsize},
  tr/.style={->, semithick, draw=black!85},
  eg/.style={->, semithick, densely dashed, draw=orange!75!black},
  info/.style={->, thin, densely dotted, draw=black!75},
  lab/.style={font=\scriptsize, align=center, inner sep=1.5pt},
  rt/.style={font=\scriptsize\ttfamily, inner sep=1.5pt}
]
\fill[black!3, rounded corners=6pt] (-1.07,-2.75) rectangle (16.94,2.6);
\draw[black!65, very thick, rounded corners=6pt] (-1.07,-2.75) rectangle (16.94,2.6);
\node[anchor=north west, inner sep=3pt, font=\scriptsize\bfseries]
  at (-1.07,2.6) {Local execution environment (on-device)};
\draw[black!55, densely dotted, thick, rounded corners=4pt] (3.69,-2.6) rectangle (14.45,2.1);
\fill[orange!4, rounded corners=6pt] (9.55,2.8) rectangle (12.55,4.2);
\draw[orange!75!black, dashed, rounded corners=6pt] (9.55,2.8) rectangle (12.55,4.2);
\node[anchor=west, inner sep=2pt, font=\scriptsize\bfseries, text=orange!50!black,
  align=left] at (12.6,3.5) {Cloud\\[-1pt](external)};
\node[st] (s1) at (0,0)
  {\textbf{S1} Paper reading\\[1pt]{\scriptsize $T$, memo $m$}};
\node[st, text width=18.5mm] (s2) at (2.315,0)
  {\textbf{S2} Ideation and masking\\[1pt]{\scriptsize $N$ pairs $(p_i, v_i)$}};
\node[st] (s3) at (4.78,0)
  {\textbf{S3} Hybrid leakage gate\\[1pt]{\scriptsize $v_i$ against $p_i$}};
\node[st, text width=16mm] (s4) at (6.99,0)
  {\textbf{S4} Local critique\\[1pt]{\scriptsize objections $o_i$}};
\node[st, text width=16mm] (s5) at (9.15,0)
  {\textbf{S5} Guarded routing\\[1pt]{\scriptsize route $r_i$}};
\node[st, text width=21mm] (s8) at (13.19,0)
  {\textbf{S8} Synthesis and grounding audit\\[1pt]{\scriptsize plan $q_i$, audit $z_i$}};
\node[st, text width=19.5mm] (s9) at (15.745,0)
  {\textbf{S9} Decision and local tournament\\[1pt]{\scriptsize win score $s_i$}};
\node[st, text width=21mm, minimum height=10mm] (s6) at (6.0,-1.85)
  {\textbf{S6} Local revision\\[1pt]{\scriptsize revise $p_i$ and $v_i$}};
\node[term] (stop) at (11.1,-1.85) {discarded,\\[-1pt]no plan};
\node[term] (rec) at (15.745,-1.85) {recommended\\[-1pt]plan};
\node[st, text width=19mm, minimum height=9mm] (s7) at (11.05,1.45)
  {\textbf{S7} Masked consultation\\[1pt]{\scriptsize send-site check}};
\node[cl] (m4) at (11.05,3.5)
  {\textbf{M4} Cloud call\\[1pt]{\scriptsize hosted model}};
\draw[tr] (s1) -- (s2);
\draw[tr] (s2) -- (s3);
\draw[tr] (s3) -- (s4);
\draw[tr] (s4) -- (s5);
\draw[tr] (s5) -- node[rt, above] {ITERATE\_LOCAL} node[lab, below] {after $k$ rounds} (s8);
\draw[tr] (s8) -- (s9);
\draw[tr] (s9) -- (rec);
\draw[tr] (s5.south) |- node[pos=0.75, rt, above] {ITERATE\_LOCAL}
  node[pos=0.75, lab, below] {round $< k$} (s6.east);
\draw[tr] (s6.west) -| (s3.south);
\draw[tr] ([xshift=3.5mm]s5.south) |- node[pos=0.75, rt, above] {STOP} (stop.west);
\draw[info] ([xshift=-1mm]s3.north) to[bend left=10]
  node[lab, above, pos=0.5] {gate verdict read by the guards} ([xshift=-2mm]s5.north);
\draw[tr] ([xshift=-2.5mm]s8.south) to[out=-110, in=-70, looseness=2.4]
  ([xshift=2.5mm]s8.south);
\node[lab, anchor=north] at ([yshift=-4.2mm]s8.south) {at most one corrective\\re-synthesis};
\draw[tr] ([xshift=3mm]s5.north) |- (s7.west);
\node[rt, anchor=south east] at (10.0,1.5) {ESCALATE\_MASKED};
\draw[eg] ([xshift=-4mm]s7.north) -- ([xshift=-4mm]s7.north |- m4.south);
\node[lab, anchor=east] at (10.6,2.35) {masked $v_i$ only};
\draw[eg] ([xshift=4mm]s7.north |- m4.south) -- ([xshift=4mm]s7.north);
\node[lab, anchor=west] at (11.5,2.35) {reply $f_i$};
\draw[tr] (s7.east) -| (s8.north);
\node[lab, anchor=west] at (13.19,1.05) {$f_i$};
\begin{scope}[shift={(-0.75,-3.15)}, font=\scriptsize]
  \node[draw=blue!55!black, fill=blue!7, rounded corners=1.5pt, minimum width=6mm, minimum height=3mm] (l1) at (0,0) {};
  \node[anchor=west] at (l1.east) {local state};
  \node[draw=orange!75!black, fill=orange!14, dashed, rounded corners=1.5pt, minimum width=6mm, minimum height=3mm] (l2) at (2.35,0) {};
  \node[anchor=west] at (l2.east) {cloud call};
  \draw[tr] (4.55,0) -- +(0.8,0) node[anchor=west, black] {local transition};
  \draw[eg] (7.6,0) -- +(0.8,0) node[anchor=west, black] {masked query or reply};
  \draw[info] (11.3,0) -- +(0.8,0) node[anchor=west, black] {verdict read by guards};
  \draw[black!55, densely dotted, thick, rounded corners=1.5pt] (14.75,-0.15) rectangle +(0.6,0.3);
  \node[anchor=west] at (15.35,0) {per candidate};
\end{scope}
\end{tikzpicture}}
\caption{Finite-state machine of \PAIR{} for one input paper, in which all states run on the local machine and only the masked request of the masked consultation (S7) leaves it. S1 extracts the text $T$ and the memo $m$, after which S2 generates all $N$ private candidates $p_i$ with their masked abstractions $v_i$ before S3 to S8 process each candidate. The route \texttt{ITERATE\_LOCAL} triggers at most $k$ local revisions (S6) that re-enter the leakage gate (S3), whereas \texttt{ESCALATE\_MASKED} reaches S7 only if the gate passed and no objection is fatal. After its send-site check succeeds, S7 sends the masked request to M4 and passes the reply $f_i$ on to S8. Every candidate that is not stopped reaches the synthesis and grounding audit (S8) before S9 records the decision and a local pairwise tournament selects the recommendation.}
\label{fig:fsm}
\end{figure}

\subsection{From a Single Prompt to PAIR}\label{sec:overview}

Considering the task of recommending a research direction for a given paper, the most direct approach is to hand the paper to a language model and ask for one. That is, given a paper $P$ with extracted text $T$ and a research goal $g$ asking for a novel, feasible extension with a concrete first experiment, one call returns an idea card with a title, hypothesis, mechanism, first experiment and kill criterion. In the following, we will refer to this call, made with greedy decoding, the ideator model of \PAIR{} and a generic ideation prompt (Table~\ref{tab:prompts} in the appendix), as the single-prompt approach.

A fundamental problem of single-prompt ideation is that it commits to the first direction the model produces. Sampling-based methods, in particular, best-of-n selection with a verifier~\cite{bon}, aim to circumvent this problem by drawing several candidates and keeping the one that a scoring function prefers. In the following, we will refer to four single-prompt calls, each emphasizing a different research angle, together with a local rubric that keeps the highest-scoring card, as the best-of-four approach, which we regard as a stronger sampling baseline by design, since it draws four candidates and selects among them.

Yet, one particular characteristic of rubric-based selection is that it scores each card on its own, without a critique that names its weaknesses. To circumvent that, we can let a strong hosted model generate an idea from the full extracted text, critique it and synthesize a final idea from the card and its critique. In the following, we will refer to these three calls as the unmasked cloud workflow.

Although the unmasked cloud workflow adds critique and synthesis, it does not keep the source paper or its intermediate ideas on the local machine. Hybrid designs of local and hosted language models tackle this issue by keeping sensitive content local~\cite{papillon2025}. Following that, we design \PAIR{} to combine the candidate pool of sampling with the critique and synthesis of the unmasked cloud workflow on a single workstation and to consult a hosted model only through masked abstractions.

Formally, given $P$, $g$, a candidate pool size $N$ and a revision limit $k$, \PAIR{} returns a recommended research plan $q^{\star}$, a decision record with a shortlist of escalated plans and the typed artifacts that document how $q^{\star}$ was obtained. Its ideator M1, critic M2 from another model family, verifier M3 and reviser run locally, where the runtime refuses to dispatch M1, M2 or M3 to a non-local provider and binds the reviser to the local provider (Table~\ref{tab:roles}). As Fig.~\ref{fig:fsm} shows, \PAIR{} processes a paper in nine states that all run on the local machine, where only the masked request of S7 to the optional outsider M4 leaves it. Table~\ref{tab:prompts} lists the system prompts of all states.

\subsection{Candidate Generation and Local Deliberation}\label{sec:local}

Like our best-of-four approach, \PAIR{} starts from a pool of candidates. That is, given $P$, $g$ and $N$, we consider private candidate ideas $\{p_1,\dots,p_N\}$, where each $p_i$ emphasizes one of four research angles in turn, namely computational efficiency, robustness, evaluation methodology and low-resource settings. In S1, the common reader of Section~\ref{sec:corpora} extracts $T$, which M1 condenses into a memo $m$ of the problem, main claim, method, assumptions, weak points, missing ablations and follow-up questions. In S2, M1 then generates all $N$ ideas from $T$, $m$ and $g$ with a prompt that asks for a falsifiable hypothesis, an implementable mechanism, one runnable first experiment on the datasets and metrics of the paper and a measurable kill criterion, passing each candidate the titles of the earlier ones to avoid repetition. Immediately after each $p_i$, M1 derives from $p_i$ alone a masked abstraction $v_i$, or mask, with a task family, generic objective, broad constraints, public evaluation shape and public context, written against an adversary who reads only the mask and tries to reconstruct the method. A mask is meant to be generic enough to pass the leakage gate yet specific enough for a literature-aware reviewer.

Yet, a pool alone does not confront any candidate with objections. To circumvent that, once the pool is complete, \PAIR{} processes the candidates one after another, where the leakage gate checks $v_i$ in S3 and the critic M2 reviews $p_i$ adversarially and without the paper in S4. The critic is asked for three to five objections $o_i$ (the runtime keeps at most eight), each with a severity of low, medium, high or fatal, together with missing controls. We use a separate critic, since the limits of intrinsic self-correction have been documented~\cite{huang2024selfcorrect}, while the grounding in the paper is left to S8.

Although the critic names the weaknesses of a candidate, it does not decide what to do with them. In S5, M1 therefore proposes a route $r_i$ from the objections, the missing controls and the gate verdict, where \texttt{STOP} abandons the candidate, \texttt{ITERATE\_LOCAL} keeps it on the machine and \texttt{ESCALATE\_MASKED} requests a masked consultation. If the route is \texttt{ITERATE\_LOCAL}, the reviser rewrites the idea and its mask in S6 from the current idea and its unresolved objections, instructed to keep the method name and mechanism wording out of the mask. The revised pair passes S3 to S5 again, where revision continues only while the route remains \texttt{ITERATE\_LOCAL} and for at most $k$ rounds, so that $k=0$ disables S6.

\subsection{Confidentiality and Masked Consultation}\label{sec:privacy}

Recalling our unmasked cloud workflow, we note that a hosted model can add a literature-aware perspective, which \PAIR{} retains through a masked view. To this end, we assign every artifact one of three confidentiality levels, \texttt{PUBLIC} (e.g.\ the memo, which summarizes the source paper and also stays local), \texttt{MASKED} (the outsider responses that S7 receives and the masks, which may leave the machine only through S7) or \texttt{PRIVATE} (all others, including ideas and plans, which never leave it).

The primary focus of the leakage gate is to decide whether a mask hides the novelty-bearing content of its candidate. Its secondary focus is to give the routing state an enforceable verdict. In a lexical stage, the gate collects in a set $U_i$ the terms and two- or three-term phrases that the private fields of $p_i$ share with the five outgoing fields of $v_i$, apart from stopwords, terms of at most two letters without a digit and a fixed list of generic research and machine-translation terms. M1 then labels each element as generic or novelty-bearing, where unlabeled phrases and unparsable replies count as novelty-bearing. Since language models can infer what a text does not state~\cite{staab2024beyond}, a paraphrase judge also compares the title, hypothesis and mechanism of $p_i$ with the mask and sets $h_i = 1$ when it reports a leak with a risk of at least 0.5, whereas an unreadable reply leaves $h_i = 0$. Formally, given $U_i$, the label $c(u)$ of each $u \in U_i$ and $h_i \in \{0,1\}$, we define the gate verdict as
\begin{equation}\label{eq:gate}
a_i = (1 - h_i) \prod_{u \in U_i} \mathbf{1}\big[c(u) = \text{\textsc{generic}}\big],
\end{equation}
where only $a_i = 1$ yields a passing leakage report and an empty $U_i$ leaves the verdict to the paraphrase judge.

Since the router is itself a language model, it may propose \texttt{ESCALATE\_MASKED} even for a mask that the verdict from \eqref{eq:gate} rejects. To circumvent that, the runtime only ever lowers routes, turning a proposed \texttt{ESCALATE\_MASKED} into \texttt{ITERATE\_LOCAL} whenever the current mask lacks a passing leakage report or the current critique contains a fatal objection. Before contacting the hosted model, S7 checks again that it received a \texttt{MASKED} artifact with a passing report. In the following, we will refer to these two checks as the routing guard and the send-site check.

With our masked consultation, we work with the assumption that a literature-aware reviewer can name strong baselines, evaluation pitfalls and directions for novelty from the five masked fields alone. The request therefore carries only a fixed system prompt, the five audited fields of $v_i$ and a fixed query that restates three of them, with no run, paper or candidate identifier, although a mask may still name public benchmarks of the source paper. S7 stores the reply $f_i$ as a \texttt{MASKED} artifact with its API-reported token usage (Section~\ref{sec:measurement}). Note that, since not every candidate needs outside feedback, \PAIR{} consults M4 only for candidates that the router escalates and the guards admit, whereas it runs entirely locally with S7 switched off, in which case S8 receives a fixed placeholder in place of the outsider feedback of escalated candidates. Rather than a formal guarantee such as differential privacy~\cite{dwork2006dp} or a cryptographic one, the confidentiality levels, the gate and the two checks form a practical information-flow control that the runtime enforces at identifiable locations.

\subsection{Plan Synthesis and Grounding Verification}\label{sec:synthesis}

Although critique, revision and consultation raise and address the objections to a candidate, they do not by themselves turn it into an executable study. In S8, M1 therefore turns every candidate that was not stopped into a plan $q_i$ from $T$, $p_i$, the objections with their severities, the route with its unresolved objections and $f_i$ when it exists. We ask for the strongest version of the idea that answers the objections, reuses the outsider's baselines and keeps the terminology, datasets and metrics of the paper, with a framing, hypothesis, first experiment, baselines, risk mitigations, kill criterion and recommendation score in $[0,1]$.

To keep the plan faithful to the paper, we then let the verifier M3 read only the problem, main claim and method from $m$, the title and mechanism of $p_i$ and the framing, hypothesis, first experiment, baselines and kill criterion of $q_i$. It returns an audit $z_i$ with a grounding score in $[0,1]$ and issues that name unsupported claims. Note that the verifier does not read $f_i$, so that by its instructions a baseline that only the outsider names counts as unsupported. If $z_i$ lists an issue and its score is below 0.8, S8 re-synthesizes the plan once with up to eight issues appended and audits it again.

\subsection{Local Pairwise Selection}\label{sec:tournament}

In S9, \PAIR{} records a shortlist of escalated plans with sufficient recommendation and grounding scores and a lexicographic ranking that orders plans by their route, with escalated plans first, then by fewer unresolved objections, fewer high or fatal objections and higher grounding scores. Since escalation requires a passing gate without a fatal objection, the shortlist and this ranking mix a confidentiality outcome with quality signals and, like any card-only selection, the ranking does not see the paper. To avoid both, \PAIR{} keeps the shortlist in its decision record rather than as a constraint on $q^{\star}$ and selects its recommendation in a local pairwise tournament that reads the paper alongside every pair of plans, including plans that stayed local.

Turning our attention to this tournament, we note that LLM evaluators are sensitive to presentation order~\cite{wang2024notfair}. Once the plans exist, we can construct the eligible set $E$ of all candidates with a synthesized plan, which excludes failed generations and synthesis fallbacks. For every pair of plans, shown as idea cards, the critic M2 reads the first 12,000 characters of $T$ and decides without ties which plan has the greater overall research merit, in the spirit of LLM-based rankers~\cite{llmrank}. Given that, considering $i, j \in E$ and an order $o \in \{1,2\}$, where $o=1$ shows $i$ first, we set $b_{ij}^{(o)} = 1$ if the critic prefers $i$ over $j$ in order $o$ and $b_{ij}^{(o)} = 0$ otherwise, which yields the win score
\begin{equation}\label{eq:winscore}
s_i = \sum_{j \in E \setminus \{i\}} \sum_{o=1}^{2} b_{ij}^{(o)},
\end{equation}
where an unparsable verdict credits neither candidate. Since every pair is judged in both orders, a verdict that follows the presentation order alone gives each plan of the pair one point, whereas a plan gains both points of a pair only if the critic prefers it in both orders. With $n = |E|$, the tournament makes $n(n-1)$ ordered judgments, up to 56 for $N = 8$.

The candidate with the highest win score becomes the recommendation $q^{\star}$. Should several candidates share this score, \PAIR{} picks the top eligible candidate under the lexicographic key if it is among them and otherwise the tied candidate with the lowest index.

\begin{algorithm}[t]
\small
\DontPrintSemicolon
\SetArgSty{textup}
\SetKw{KwAnd}{and}
\SetKw{KwOr}{or}
\SetKw{KwContinue}{continue}
\SetKwProg{Fn}{Function}{:}{}
\SetKwComment{tcp}{// }{}
\SetCommentSty{textit}
\SetAlCapFnt{\footnotesize}
\SetAlCapNameFnt{\footnotesize}
\caption{\PAIR{} for one input paper, in which every function except \textsc{Consult} runs locally. \textsc{Ideate} receives only the titles of the earlier candidates. The route $r_i$ carries its unresolved objections, $\gamma$ is the grounding score and \textsc{View} keeps the five audited mask fields. \textsc{Compare} returns the index of the plan that M2 prefers or none for an unparsable verdict and \textsc{LexPick} returns the top candidate of $E$ under the lexicographic key.}
\label{alg:pair}
\KwIn{paper $P$, goal $g$, pool size $N$, revision limit $k$}
\KwOut{recommended plan $q^{\star}$ and decision record $d$}
$T \leftarrow \textsc{Read}(P)$;\ \ $m \leftarrow \textsc{Memo}(T)$ \tcp*[r]{S1}
\For(\tcp*[f]{S2}){$i \leftarrow 1$ \KwTo $N$}{
  $p_i \leftarrow \textsc{Ideate}(T, m, g, i, \textsc{Titles}(p_{1:i-1}))$\;
  $v_i \leftarrow \textsc{Mask}(p_i)$\;
}
$\mathcal{C} \leftarrow \emptyset$\;
\For(\tcp*[f]{S3 to S8 per candidate}){$i \leftarrow 1$ \KwTo $N$}{
  $(a_i, o_i, r_i) \leftarrow \textsc{Check}(p_i, v_i)$;\ \ $\ell \leftarrow 0$;\ \ $f_i \leftarrow \emptyset$\;
  \While{$r_i = \texttt{ITERATE\_LOCAL}$ \KwAnd $\ell < k$}{
    $(p_i, v_i) \leftarrow \textsc{Revise}(p_i, o_i, r_i)$ \tcp*[r]{S6}
    $(a_i, o_i, r_i) \leftarrow \textsc{Check}(p_i, v_i)$;\ \ $\ell \leftarrow \ell + 1$\;
  }
  \lIf{$r_i = \texttt{STOP}$}{\KwContinue}
  \If(\tcp*[f]{S7, optional}){$r_i = \texttt{ESCALATE\_MASKED}$}{
    $\textsc{AssertSafe}(v_i, a_i)$ \tcp*[r]{send-site check}
    $f_i \leftarrow \textsc{Consult}(\textsc{View}(v_i))$\;
  }
  $q_i \leftarrow \textsc{Synthesize}(T, p_i, o_i, r_i, f_i)$ \tcp*[r]{S8}
  $z_i \leftarrow \textsc{Audit}(m, p_i, q_i)$\;
  \If(\tcp*[f]{at most once}){$z_i$ lists issues \KwAnd $\gamma(z_i) < 0.8$}{
    $q_i \leftarrow \textsc{Synthesize}(T, p_i, o_i, r_i, f_i, z_i)$\;
    $z_i \leftarrow \textsc{Audit}(m, p_i, q_i)$\;
  }
  $\mathcal{C} \leftarrow \mathcal{C} \cup \{i\}$\;
}
$d \leftarrow \textsc{Decide}(\{(r_i, o_i, z_i, q_i)\}_{i \in \mathcal{C}})$ \tcp*[r]{S9, decision}
$E \leftarrow \{i \in \mathcal{C} : q_i \text{ is eligible}\}$;\ \ $s_i \leftarrow 0$ \textbf{for all} $i \in E$\;
\lIf{$E = \emptyset$}{\KwRet{no recommendation and $d$}}
\ForEach(\tcp*[f]{S9, Eq.~\eqref{eq:winscore}}){$i, j \in E$ with $i < j$}{
  \ForEach(\tcp*[f]{both orders}){$(x, y) \in \{(i, j), (j, i)\}$}{
    $w \leftarrow \textsc{Compare}(T, q_x, q_y)$\;
    \lIf{$w \in \{x, y\}$}{$s_w \leftarrow s_w + 1$}
  }
}
$L \leftarrow \{i \in E : s_i = \max_{j \in E} s_j\}$;\ \ $i^{\mathrm{lex}} \leftarrow \textsc{LexPick}(E)$\;
\leIf{$i^{\mathrm{lex}} \in L$}{$i^{\star} \leftarrow i^{\mathrm{lex}}$}{$i^{\star} \leftarrow \min L$}
\KwRet{$q^{\star} = q_{i^{\star}}$ and $d$}\;
\BlankLine
\Fn{\textup{$\textsc{Check}(p, v)$}}{
  $a \leftarrow \textsc{Gate}(p, v)$ \tcp*[r]{S3, Eq.~\eqref{eq:gate}}
  $o \leftarrow \textsc{Critique}(p)$ \tcp*[r]{S4}
  $r \leftarrow \textsc{Route}(o, a)$ \tcp*[r]{S5, proposal}
  \If(\tcp*[f]{routing guard}){$r = \texttt{ESCALATE\_MASKED}$}{
    \lIf{$a = 0$ \KwOr $\mathrm{fatal}(o)$}{$r \leftarrow \texttt{ITERATE\_LOCAL}$}
  }
  \KwRet{$(a, o, r)$}\;
}
\end{algorithm}

In Algorithm~\ref{alg:pair}, which summarizes how \PAIR{} processes one paper, every state up to the S9 decision stores the final version of what it produces as a typed artifact with its confidentiality level, from the memo and the masks to the critiques, routes and audited plans. With $q^{\star}$ and the shortlist, this trail of artifacts forms the output that a researcher receives and makes the control flow behind every recommendation inspectable.

\section{Experimental Methodology}\label{sec:experimental}

\subsection{Evaluation Questions}\label{sec:rq}

Since \PAIR{} enforces its confidentiality boundary by construction, our comparisons of judged merit ask whether this constraint costs recommendation quality and follow the steps that led to \PAIR{} in Section~\ref{sec:overview}, adding self-refinement. We first examine whether \PAIR{} recommends research directions of higher judged overall merit than our single-prompt, best-of-four and self-refinement approaches. We then study how its recommendations vary with the candidate pool size $N \in \{2,4,8\}$ and the revision limit $k \in \{0,1,2\}$ before we compare \PAIR{} with the unmasked cloud workflow in merit and cloud communication and check what its masked consultation sends (Section~\ref{sec:confchecks}). We fixed the reference configuration $N=8$ and $k=1$ before this evaluation, after preliminary experiments on the cs.CL papers, so that the stat.ME papers provide the more independent test. Since eight candidates cover each research angle twice, we consider this pool size a reasonable trade-off between the diversity of the pool and the up to 56 ordered comparisons of the local tournament.

\subsection{Paper Corpora and Common Input Reader}\label{sec:corpora}

Our 59 public arXiv papers, which Table~\ref{tab:corpus} in the appendix lists by arXiv identifier, comprise the 30 most recent submissions listed in cs.CL that the arXiv API returned on 12 June 2026 (all submitted on 11 June) and the 30 listed in stat.ME that it returned on 18 July 2026 (submitted between 14 and 16 July) except one whose PDF failed to download. Of these, 11 cs.CL and 6 stat.ME papers are cross-lists from another primary category. Every system reads a paper through one common reader that converts at most the first 20 PDF pages to text and cuts the result at 60,000 characters, so that the text $T$ of a typical paper spans about 16 pages. The local tournament and the judges read its first 12,000 characters, about three pages that include the abstract, as paper context.

\subsection{Compared Systems}\label{sec:baselines}

We have evaluated five different systems: our single-prompt approach, our best-of-four approach, our self-refinement approach, the unmasked cloud workflow and \PAIR{}. All four baselines start from a generic ideation prompt (Table~\ref{tab:prompts}), whereas the ideation and synthesis prompts of \PAIR{} additionally demand a falsifiable hypothesis, a runnable first experiment on the datasets and metrics of the paper and grounding in its terminology. Our best-of-four approach makes four single-prompt calls that each emphasize one research angle of S2 and keeps the card with the highest rubric score. M1 assigns this score to every card on its own, without the paper, weighting novelty, feasibility, specificity and grounding by 0.35, 0.25, 0.20 and 0.20 respectively. Note that our best-of-four approach draws four times as many candidates as our single-prompt approach but issues fewer model calls than \PAIR{}, which is why we regard it as a stronger sampling baseline rather than as a compute-matched one. Inspired by Self-Refine~\cite{selfrefine}, M1 also critiques its single-prompt card and revises it in two rounds with the critique and revision prompts of Table~\ref{tab:prompts}, where these critique and revision calls do not see the paper and a revision that cannot be parsed keeps the previous card. In the following, we will refer to this baseline as our self-refinement approach.

The unmasked cloud workflow uses three calls of the hosted model that serves as M4 to generate an idea from $T$ and $g$, critique the card and synthesize the final idea from the card and its critique, without masking. For the comparison of recommendations, these calls use extended output budgets of 2,500, 2,000 and 2,500 tokens, since the default budgets of 900, 400 and 900 tokens truncated at least one reply on 55 of the 59 papers. We also rewrite the nested fields of its cards as plain text, which changes only their presentation, so that all cards reach the judges in the same form.

\subsection{Model Roles and Implementation Settings}\label{sec:models}

All local models run with 4-bit weights~\cite{dettmers2023case4bit,sparrenberg2025uncertainty} and greedy decoding on a single Apple M4 Pro workstation with 64~GB of memory. Note that, unlike our single-prompt approach, \PAIR{} required us to run four local models in separate roles, all of which fit on this workstation, where generating the plans for one paper took about 20 minutes and the tournament a few more. As decoding is greedy and the candidate prompts of all nine configurations of a corpus are the same, including the run identifier that the memo and each candidate carry as a field, all of them start from identical memos and initial candidates. The first two or four candidates of the eight-candidate pool form the smaller pools at each revision limit, so that the smaller pools are nested within the larger one.

\begin{table}[t]
\centering
\caption{Model roles of our \PAIR{} instantiation, grouped by where each model runs. Within \PAIR{}, only the optional outsider (M4) runs outside the local workstation, while the judges of our evaluation run on a remote server. The critic, the local tournament and the judges come from model families other than those of the ideator (M1), the reviser and the outsider (M4), so that none of them evaluates content from its own model family.}
\label{tab:roles}
\footnotesize
\setlength{\tabcolsep}{3pt}
\begin{tabular}{@{}lp{3.25cm}p{3.95cm}@{}}
\toprule
Role & Model & Function \\
\midrule
\multicolumn{3}{@{}l}{\emph{On a standalone local workstation}} \\
M1 & Gemma-4-26B-A4B~\cite{gemma4} & \raggedright Memo, ideation, masking, gate classifier, paraphrase judge, routing and synthesis; single-prompt and best-of-four generation and rubric; self-refinement critique and revision \tabularnewline
M2 & Qwen3.6-35B-A3B~\cite{qwen36} & Critique and local tournament \\
M3 & Phi-4-mini~\cite{phi4mini} & Grounding audit \\
Reviser & Llama-3.1-8B~\cite{llama3} & Revision of private idea and mask \\
\midrule
\multicolumn{3}{@{}l}{\emph{Cloud}} \\
M4 & \raggedright Mistral Large 3~\cite{mistrallarge} (\texttt{mistral-large-2512}) & Optional masked consultation (S7); unmasked cloud workflow \\
\midrule
\multicolumn{3}{@{}l}{\emph{Remote evaluation server}} \\
Judges & \raggedright MiniMax-M2.5, GLM-5.3 and DeepSeek-V4-Flash & Blind pairwise evaluation \\
\bottomrule
\end{tabular}
\end{table}

\subsection{Judging Protocol and Statistical Analysis}\label{sec:judges}

We first admitted each of our three LLM judges with a small set of control comparisons, in which it preferred a strong over a deliberately vacuous idea in both presentation orders and answered identically on repeated calls. Following that, we measured recommendation quality with this LLM-as-a-judge panel~\cite{llmjudge} of MiniMax-M2.5~\cite{minimaxm25}, GLM-5.3~\cite{glm53} and DeepSeek-V4-Flash~\cite{deepseekv4}, which run on a remote evaluation server and share the overall-merit criterion of the local tournament of Section~\ref{sec:tournament} but come from three other model families. Each comparison presents two blind idea cards with a title, hypothesis, mechanism, first experiment and kill criterion after the paper context. \PAIR{} is represented by the plan that its local tournament selects, whose card combines the title and mechanism of the idea with the hypothesis, first experiment and kill criterion of the plan. The judges compare the two cards on overall research merit and, separately, on novelty, where overall merit weighs novelty holistically against feasibility, methodological soundness, grounding in the paper and concreteness. Each pair of cards was shown in an order drawn at random for every call~\cite{wang2024notfair} without allowing ties. A judge without a usable answer after one repeated request voted for the first card, which the random order turns into a coin flip and which affected 14 of the 4,914 votes of the comparisons reported here. A majority of two of the three votes decides each paper, where a system without a judgeable card loses the paper on both dimensions. This rule applied only to \PAIR{} with pools of two candidates, where neither candidate reached a synthesized plan on 2, 2 and 4 papers for $k = 0$, 1 and 2, whereas all other comparisons were judged on every paper. Excluding these papers would leave every test decision of Table~\ref{tab:grid} unchanged.

We summarize each comparison by the papers that \PAIR{} won and lost (W/L) and test it with an exact sign test, one-sided on overall merit and two-sided on novelty, complemented by a 95\% Clopper-Pearson interval for the reference configuration and a Holm correction across the nine configurations. Except for the rerun of the unmasked cloud workflow, we fixed these tests, including exact McNemar tests between configurations, before any recommendation in this evaluation was judged.

\subsection{External Exposure Measurement}\label{sec:measurement}

To quantify the communication with the hosted model between 12 and 20 October 2026, we measure the API-reported total tokens, request plus reply, of the masked consultations during generation, averaged per paper. Failed cloud calls were retried with backoff, while a masked request that was byte-identical to one that another configuration had already sent was answered from a shared cache, so that every configuration is counted with the API-reported usage of each consultation it requested, as if it had run alone. We count the unmasked cloud workflow in the same way over its three calls with both output budgets of Section~\ref{sec:baselines}, whereas the judge panel belongs to our evaluation and does not enter this measure. We complement these counts with deterministic probes of the gate, the routing guard and the send-site check (including requests they must reject) and with checks of the stored masks and of the requests rebuilt from them (Section~\ref{sec:confchecks}).

\section{Experimental Results}\label{sec:results}

Since the value of a research direction depends on both its novelty and its feasibility, we take judged overall merit, which weighs both with the further criteria of Section~\ref{sec:judges}, as our main evaluation metric and report novelty as a second dimension. Table~\ref{tab:main} summarizes the paper-level preferences for the reference configuration.
Across the comparisons reported here, each pair of judges agreed on 63\% to 79\% of their verdicts on both dimensions.

\begin{table}[t]
\centering
\caption{Paper-level preferences of our LLM judge panel for the reference configuration of \PAIR{} ($N=8$, $k=1$). W/L counts the papers won by \PAIR{} or by the compared system, while the win rate and the exact one-sided sign test $p$ refer to overall merit. Unmasked cloud is compared with the nested fields of its cards rewritten as plain text (56/3 before this rewrite).}
\label{tab:main}
\footnotesize
\setlength{\tabcolsep}{2.4pt}
\begin{tabular}{lrcccc}
\toprule
\PAIR{} compared with & Papers & Overall & Novelty & Win & $p$ \\
 & & W/L & W/L & rate & \\
\midrule
Single prompt, all papers & 59 & 40/19 & 34/25 & 67.8\% & 0.0043 \\
Single prompt, cs.CL & 30 & 20/10 & 16/14 & 66.7\% & 0.049 \\
Single prompt, stat.ME & 29 & 20/9 & 18/11 & 69.0\% & 0.031 \\
\midrule
Best of four, all papers & 59 & 42/17 & 30/29 & 71.2\% & $7.7{\times}10^{-4}$ \\
Self-refinement, all papers & 59 & 59/0 & 20/39 & 100.0\% & $1.7{\times}10^{-18}$ \\
Unmasked cloud, all papers & 59 & 54/5 & 42/17 & 91.5\% & $9.5{\times}10^{-12}$ \\
\bottomrule
\end{tabular}
\end{table}

\subsection{Comparison with the Single-Prompt Approach}\label{sec:mainresult}

For the reference configuration, the panel preferred \PAIR{} over our single-prompt approach on 40 of the 59 papers, a win rate of 67.8\% ($p=0.0043$, Clopper-Pearson interval 54.4\% to 79.4\%) that remains significant after the Holm correction ($p=0.030$), with preferences on both cs.CL (20/10) and stat.ME (20/9). On novelty, the 34/25 in favor of \PAIR{} is not significant (two-sided $p=0.30$), so that its advantage lies in overall merit rather than in novelty. Since both systems read the same text with the same model but \PAIR{} uses more demanding prompts (Table~\ref{tab:prompts}), we attribute this result to the complete configuration including its prompts rather than to its deliberation alone. Two further runs of the reference configuration on cs.CL with other run identifiers, which act as a seed under greedy decoding since they enter the local ideation and synthesis prompts, yielded 22/8 and 20/10 against our single-prompt approach, which was drawn once. In the reference configuration, $q^{\star}$ was on the shortlist for 36 of the 59 papers, while of the other 23 recommendations, which include the 4 papers with an empty shortlist, 18 came from plans that stayed local and 5 from escalated plans below the score thresholds.

\subsection{Comparison with a Stronger Sampling Baseline}\label{sec:bestof}

Against our best-of-four approach, which also selects among several candidates, the panel preferred \PAIR{} on 42 of the 59 papers ($p=7.7\times10^{-4}$) with 23/7 on cs.CL and 19/10 on stat.ME, whereas novelty was even at 30/29. Since we compared our single-prompt and best-of-four approaches only with \PAIR{}, these results do not rank them.

\subsection{Comparison with Self-Refinement}\label{sec:selfrefine}

Our analysis plan also included our self-refinement approach~\cite{selfrefine}, over which the panel preferred \PAIR{} on overall merit on all 59 papers ($p=1.7\times10^{-18}$), with 30/0 on cs.CL and 29/0 on stat.ME and all three judges in agreement on 56 of them. Since every self-refined card was complete and judged, this result is not due to missing cards. Rather, it is consistent with revisions that see only the card and not the paper: in a post hoc check, on average 42\% of the distinct content words\footnote{Words of at least four letters outside a short stop list, over all five card fields, matched as whole words.} of a self-refined card occur in the text $T$ of its paper, compared with 58\% for the single-prompt cards and 57\% for \PAIR{}, with this share lower than for the single-prompt card on 58 of the 59 papers. At the same time, the panel judged the self-refined cards more novel than \PAIR{} on 39 of the 59 papers (W/L 20/39, two-sided $p=0.018$), with 10/20 on cs.CL and 10/19 on stat.ME, although \PAIR{} had led the single-prompt cards on novelty with 34/25. These results suggest that our self-refinement approach trades grounding for novelty, which our overall criterion weighs against it, whereas the synthesis of \PAIR{} reads the paper and its grounding audit checks every plan against the memo.

\subsection{Sensitivity to Candidate Pool Size and Revision Limit}\label{sec:configs}

\begin{table}[t]
\centering
\caption{Overall W/L of \PAIR{} against our single-prompt approach on the 59 papers for each revision limit $k$ (rows) and candidate pool size $N$ (columns). Bold entries remain significant after the Holm correction for the nine comparisons and the asterisk marks the reference configuration.}
\label{tab:grid}
\footnotesize
\begin{tabular}{lccc}
\toprule
 & \multicolumn{3}{c}{Candidate pool size} \\
\cmidrule(lr){2-4}
Revision limit & $N=2$ & $N=4$ & $N=8$ \\
\midrule
$k=0$ & 32/27 & 38/21 & \textbf{42/17} \\
$k=1$ & 37/22 & 36/23 & \textbf{40/19}$^{\ast}$ \\
$k=2$ & 31/28 & \textbf{42/17} & \textbf{40/19} \\
\bottomrule
\end{tabular}
\end{table}

Table~\ref{tab:grid} compares every combination of pool size and revision limit with our single-prompt approach, against which \PAIR{} received more wins than losses in all nine configurations. After the Holm correction, the eight-candidate pool remained significant at every revision limit, as did the four-candidate pool with $k=2$ (largest adjusted $p=0.030$). The paired comparisons between configurations, which contrast their per-paper outcomes against our single-prompt approach, however, found no significant difference between pools of four and eight candidates at any revision limit or between revision limits at $N=8$, where $k=0$ and $k=1$ differed on only 14 papers (8 to 6). Since revision only changes the candidates that the router initially keeps local, $k=0$ and $k=1$ presented the same card to the judges on 35 of the 59 papers. We thus regard eight candidates as a safe default rather than the best setting, while revision had no detectable effect on judged merit.

\subsection{Comparison with the Unmasked Cloud Workflow}\label{sec:exposure}

\begin{table}[t]
\centering
\caption{Cloud communication per paper during generation. For \PAIR{}, cloud calls are the masked consultations (S7) of the reference configuration and tokens are the API-reported request and reply totals. For the unmasked cloud workflow, tokens cover its three calls with the extended and the default output budgets, while the ratio relates each to \PAIR{} on all papers. Since the records of this workflow keep only the token total of its three calls, we estimate the public paper text at about 14,700 tokens per paper by subtracting from this total all other request and reply text, converted at about 4.4 characters per token, the rate implied by its two budget runs on identical paper text.}
\label{tab:exposure}
\footnotesize
\begin{tabular}{lrrr}
\toprule
System & Cloud & Cloud & Ratio \\
 & calls & tokens & \\
\midrule
\PAIR{}, cs.CL (30 papers) & 3.57 & 4,028 & -- \\
\PAIR{}, stat.ME (29 papers) & 3.24 & 3,723 & -- \\
\PAIR{}, all papers (59) & 3.41 & 3,878 & -- \\
\midrule
Unmasked cloud, extended budgets & 3 & 19,482 & 5.0$\times$ \\
Unmasked cloud, default budgets & 3 & 18,523 & 4.8$\times$ \\
\bottomrule
\end{tabular}
\end{table}

The unmasked cloud workflow generates a single candidate from the full extracted text with the same hosted model that \PAIR{} consults only through masked abstractions. Over it, the panel preferred \PAIR{} on 54 of the 59 papers ($p=9.5\times10^{-12}$) and on 56 before the card fields of the workflow were rewritten as plain text, with 27/3 on cs.CL, 27/2 on stat.ME and 42/17 on novelty.

Turning our attention to what the hosted model receives, we note that \PAIR{} never sends it a candidate idea, whereas the hosted model of the unmasked cloud workflow generates, critiques and synthesizes every idea itself. As Table~\ref{tab:exposure} shows, the 3.41 masked consultations per paper of the reference configuration exchanged 3,878 API-reported tokens, 2,209 in the replies and 1,669 in the requests, of which we estimate about 450 for the masked fields and about 1,200 for the fixed instructions. The unmasked cloud workflow exchanged 19,482 tokens with its extended budgets and 18,523 with its default budgets, so that \PAIR{} required about a fifth of its cloud tokens. This ratio mostly reflects the public paper text of the first call of that workflow, which we estimate at about 14,700 tokens per paper, while its remaining tokens, which mainly carry the idea, its critique and the final idea, amount to about 4,800 with the extended budgets and 3,800 with the default budgets. The masked consultation averaged between 3,923 and 4,292 tokens per paper in the three independent runs of the reference configuration on cs.CL and between 3,192 and 4,273 tokens across the revision limits, which share most of their consultations.

\subsection{Confidentiality Checks}\label{sec:confchecks}

Beyond the volume of this communication, we checked its content, where the requests of all 201 masked consultations of the reference configuration rebuild exactly from the fixed system prompt, the five fields of their mask and the query restating three of them, while none of the 1,699 distinct masks that our runs stored carries a run, paper or candidate identifier in its five fields. Likewise, all 12 deterministic probes of the routing guard, the send-site check and the gate behaved as specified without placing a private value or identifier in an outgoing request. On real candidates of the reference configuration, the gate refused the revised masks of 104 of the 121 revised candidates on cs.CL and of 80 of 121 on stat.ME, whereas it had refused the initial masks of only 14 and 11 of these candidates, so that most revised candidates stayed local and only 6 and 14 of them reached the masked consultation. As the verifier does not read $f_i$ (Section~\ref{sec:synthesis}), we also examined how the grounding audit treated baselines that only the outsider names. Although most escalated plans with a parsed outsider reply named such a baseline, only 10 of their 181 final audits raised one as an issue. Escalated plans received mean grounding scores close to those of plans that stayed local (0.71 against 0.72 on cs.CL and 0.76 against 0.78 on stat.ME). Unparsable replies of the hosted model, 13 of 107 on cs.CL and 7 of 94 on stat.ME, still count in Table~\ref{tab:exposure} although synthesis proceeded without their feedback.

\section{Discussion and Limitations}\label{sec:discussion}

As our comparisons evaluate the configuration of \PAIR{} as a whole, we read them as evidence for the complete system rather than for any single component. Four local models with 4-bit weights run on one workstation, on which the source paper and every candidate idea stay, while the masked consultation, the only call that leaves this workstation, is gate-approved and counted in tokens. A research group can trace every recommendation back to the objections raised against its candidate and to the representation that was eligible to leave the machine. Since S7 is optional, a group can switch the masked consultation off for highly sensitive material, so that every model call stays on the workstation, whereas all configurations evaluated here consulted the hosted model for the candidates that the router escalated and the guards admitted. Where generation time matters, a four-candidate pool shortens the tournament (which grows quadratically with the number of plans) and $k=0$ shortened generation by about one and a half minutes per paper without a detectable change in judged merit.

Our study has several limitations. First, our LLM judges serve only as a scalable proxy for expert assessment and our 59 papers stem from a single submission day in cs.CL and three in stat.ME. Second, the baselines use a generic ideation prompt, so that our comparisons do not separate the prompts of \PAIR{} from its deliberation. Our self-refinement approach revises its card without the paper, whereas Self-Refine~\cite{selfrefine} passes the input to its feedback and refinement steps, so that our result speaks for this card-only variant rather than for self-refinement in general. Likewise, every configuration that we evaluated consulted the hosted model, so that the contribution of the masked consultation to judged merit and the merit of fully local operation remain open. Third, we fixed the reference configuration after preliminary experiments on the cs.CL papers, which makes stat.ME the more independent test. Local revision (S6) showed no detectable effect on judged merit, where $k=0$ performed on par with $k=1$ and the gate refused most revised masks, so that these candidates stayed local. In addition, over our local baselines the advantage of \PAIR{} lies in overall merit rather than in novelty, on which its 34/25 and 30/29 over our single-prompt and best-of-four approaches were not significant and our self-refinement approach was preferred on 39 of the 59 papers. Fourth, the gate provides a practical control rather than a formal guarantee, since its language-model checks run on M1, which also writes the initial masks. Moreover, an unreadable reply of the paraphrase judge does not block a mask, a mask may name public benchmarks of the source paper and the grounding audit does not read the outsider reply, so that it may count a baseline that only the outsider names as unsupported. Finally, our token counts and checks establish how much \PAIR{} exchanges with the hosted model and what it sends but not what this model could infer from the masked abstractions, which a reconstruction test, in which an adversary model tries to recover each private idea from its mask, would quantify.

\section{Conclusion}\label{sec:conclusion}

In this paper, we introduced \PAIR{}, a private agentic ideation recommender built from a finite-state machine of local language models, a leakage gate and a local pairwise tournament. On the same extracted text of 59 papers from two domains, three blind LLM judges preferred its recommendations on overall merit over a generic single prompt, a best-of-four sampling approach and an unmasked cloud workflow. The hosted model consulted by \PAIR{} received only masked abstractions approved by the gate, so that the source paper and every candidate idea stayed on the local workstation. \PAIR{} thereby exchanged about a fifth of the cloud tokens of the unmasked cloud workflow, which spent most of its tokens on the public paper text. Our future work will give the baselines the prompts of \PAIR{} to separate prompting from deliberation, test with an adversary model whether the private ideas can be reconstructed from their masks, adapt \PAIR{} to further scientific domains and evaluate it in studies with human domain experts, which can also assess how researchers work with its shortlist and execution trace. Moreover, the routing proposal and the pairwise comparisons of the tournament choose among a few known options. Such decisions could be taken by locally run System One models, i.e.\ decision models that return a typed output such as a choice, a probability or a score instead of free text~\cite{deusser2026jev,geuter2026inner,berghaus2026looping}, which would escalate only their uncertain decisions to the generative models~\cite{subramanian2026jev} to lower the cost of deliberation. In the gate, such a model could add refusals as a further factor of the verdict in~\eqref{eq:gate} but never pass a mask that the existing checks refuse.

\section*{Acknowledgments}

We thank the anonymous reviewers for their insightful comments and suggestions.

This research has been partially funded by the Federal Ministry of Education and Research of Germany and the state of North-Rhine Westphalia as part of the Lamarr-Institute for Machine Learning and Artificial Intelligence.

\bibliographystyle{unsrtnat}
\bibliography{bib}

@article{huang2025deep,
  title = {Deep research agents: A systematic examination and roadmap},
  author = {Huang, Yuxuan and Chen, Yihang and Zhang, Haozheng and Li, Kang and Zhou, Huichi and Fang, Meng and Yang, Linyi and Li, Xiaoguang and Shang, Lifeng and Xu, Songcen and others},
  journal = {arXiv preprint arXiv:2506.18096},
  year = {2025}
}

@inproceedings{guo2025ideabench,
  title = {{IdeaBench}: Benchmarking Large Language Models for research idea generation},
  author = {Guo, Sikun and Shariatmadari, Amir Hassan and Xiong, Guangzhi and Huang, Albert and Kim, Myles and Williams, Corey M and Bekiranov, Stefan and Zhang, Aidong},
  booktitle = {Proceedings of the 31st ACM SIGKDD Conference on Knowledge Discovery and Data Mining V. 2},
  year = {2025}
}

@inproceedings{si2025ideas,
  author = {Si, Chenglei and Yang, Diyi and Hashimoto, Tatsunori},
  title = {Can {LLM}s Generate Novel Research Ideas? {A} Large-Scale Human Study with 100+ {NLP} Researchers},
  booktitle = {The Thirteenth International Conference on Learning Representations (ICLR)},
  year = {2025}
}

@inproceedings{selfrefine,
  author = {Madaan, Aman and Tandon, Niket and Gupta, Prakhar and Hallinan, Skyler and Gao, Luyu and Wiegreffe, Sarah and Alon, Uri and Dziri, Nouha and Prabhumoye, Shrimai and Yang, Yiming and Gupta, Shashank and Majumder, Bodhisattwa Prasad and Hermann, Katherine and Welleck, Sean and Yazdanbakhsh, Amir and Clark, Peter},
  title = {Self-Refine: Iterative Refinement with Self-Feedback},
  booktitle = {Advances in Neural Information Processing Systems (NeurIPS)},
  volume = {36},
  year = {2023}
}

@article{bon,
  author = {Cobbe, Karl and Kosaraju, Vineet and Bavarian, Mohammad and Chen, Mark and Jun, Heewoo and Kaiser, Lukasz and Plappert, Matthias and Tworek, Jerry and Hilton, Jacob and Nakano, Reiichiro and Hesse, Christopher and Schulman, John},
  title = {Training Verifiers to Solve Math Word Problems},
  journal = {arXiv preprint arXiv:2110.14168},
  year = {2021}
}

@inproceedings{p5,
  author = {Geng, Shijie and Liu, Shuchang and Fu, Zuohui and Ge, Yingqiang and Zhang, Yongfeng},
  title = {Recommendation as Language Processing {(RLP)}: A Unified Pretrain, Personalized Prompt and Predict Paradigm {(P5)}},
  booktitle = {Proceedings of the 16th ACM Conference on Recommender Systems (RecSys)},
  publisher = {ACM},
  year = {2022},
  doi = {10.1145/3523227.3546767}
}

@inproceedings{llmrank,
  author = {Hou, Yupeng and Zhang, Junjie and Lin, Zihan and Lu, Hongyu and Xie, Ruobing and McAuley, Julian and Zhao, Wayne Xin},
  title = {Large Language Models are Zero-Shot Rankers for Recommender Systems},
  booktitle = {Advances in Information Retrieval (ECIR), Part II},
  publisher = {Springer},
  year = {2024}
}

@inproceedings{beyondacc,
  author = {Ge, Mouzhi and Delgado-Battenfeld, Carla and Jannach, Dietmar},
  title = {Beyond Accuracy: Evaluating Recommender Systems by Coverage and Serendipity},
  booktitle = {Proceedings of the 4th ACM Conference on Recommender Systems (RecSys)},
  publisher = {ACM},
  year = {2010},
  doi = {10.1145/1864708.1864761}
}

@inproceedings{privrec,
  author = {Minto, Lorenzo and Haller, Moritz and Haddadi, Hamed and Livshits, Benjamin},
  title = {Stronger Privacy for Federated Collaborative Filtering with Implicit Feedback},
  booktitle = {Proceedings of the 15th ACM Conference on Recommender Systems (RecSys)},
  publisher = {ACM},
  year = {2021},
  doi = {10.1145/3460231.3474262}
}

@inproceedings{ondevicerec,
  author = {Xia, Xin and Yin, Hongzhi and Yu, Junliang and Wang, Qinyong and Xu, Guandong and Nguyen, Quoc Viet Hung},
  title = {On-Device Next-Item Recommendation with Self-Supervised Knowledge Distillation},
  booktitle = {Proceedings of the 45th International ACM SIGIR Conference on Research and Development in Information Retrieval (SIGIR)},
  publisher = {ACM},
  year = {2022},
  doi = {10.1145/3477495.3531775}
}

@inproceedings{extraction,
  author = {Carlini, Nicholas and Tram{\`e}r, Florian and Wallace, Eric and Jagielski, Matthew and Herbert-Voss, Ariel and Lee, Katherine and Roberts, Adam and Brown, Tom and Song, Dawn and Erlingsson, {\'U}lfar and Oprea, Alina and Raffel, Colin},
  title = {Extracting Training Data from Large Language Models},
  booktitle = {Proceedings of the 30th USENIX Security Symposium},
  year = {2021}
}

@inproceedings{llmjudge,
  author = {Zheng, Lianmin and Chiang, Wei-Lin and Sheng, Ying and Zhuang, Siyuan and Wu, Zhanghao and Zhuang, Yonghao and Lin, Zi and Li, Zhuohan and Li, Dacheng and Xing, Eric P. and Zhang, Hao and Gonzalez, Joseph E. and Stoica, Ion},
  title = {Judging {LLM}-as-a-Judge with {MT-Bench} and {Chatbot Arena}},
  booktitle = {Advances in Neural Information Processing Systems (NeurIPS), Datasets and Benchmarks Track},
  volume = {36},
  year = {2023}
}

@misc{gemma4,
  author = {Farabet, Clement and Lacombe, Olivier},
  title = {{Gemma 4}: Byte for byte, the most capable open models},
  year = {2026},
  howpublished = {\url{https://blog.google/innovation-and-ai/technology/developers-tools/gemma-4/}},
  note = {{Google} blog, accessed Oct. 2026}
}

@article{phi4mini,
  author = {Abouelenin, Abdelrahman and others},
  title = {Phi-4-Mini Technical Report: Compact yet Powerful Multimodal Language Models via Mixture-of-{LoRAs}},
  journal = {arXiv preprint arXiv:2503.01743},
  year = {2025}
}

@misc{mistrallarge,
  author = {{Mistral AI}},
  title = {Introducing {Mistral 3}},
  year = {2025},
  howpublished = {\url{https://mistral.ai/news/mistral-3}},
  note = {{Mistral AI} blog, accessed Oct. 2026}
}

@misc{qwen36,
  author = {{Qwen Team}},
  title = {{Qwen3.6-35B-A3B}: Agentic Coding Power, Now Open to All},
  year = {2026},
  howpublished = {\url{https://qwen.ai/blog?id=qwen3.6-35b-a3b}},
  note = {{Qwen} blog, accessed Nov. 2026}
}

@article{llama3,
  author = {Grattafiori, Aaron and others},
  title = {The {Llama} 3 Herd of Models},
  journal = {arXiv preprint arXiv:2407.21783},
  year = {2024}
}

@misc{minimaxm25,
  author = {{MiniMax}},
  title = {{MiniMax M2.5}: Built for Real-World Productivity},
  year = {2026},
  howpublished = {\url{https://www.minimax.io/news/minimax-m25}},
  note = {{MiniMax} news, accessed Nov. 2026}
}

@misc{glm53,
  author       = {{Z.ai}},
  title        = {{GLM-5.3}},
  year         = {2026},
  howpublished = {\url{https://huggingface.co/zai-org/GLM-5.3}},
  note         = {{Hugging Face} model card, accessed Nov. 2026}
}

@article{deepseekv4,
  author = {{DeepSeek-AI}},
  title = {{DeepSeek-V4}: Towards Highly Efficient Million-Token Context Intelligence},
  journal = {arXiv preprint arXiv:2606.19348},
  year = {2026}
}

@article{biesner2022anonymization,
  author = {David Biesner and Rajkumar Ramamurthy and Robin Stenzel and Max L{\"u}bbering and Lars Hillebrand and Anna Ladi and Maren Pielka and R{\"u}diger Loitz and Christian Bauckhage and Rafet Sifa},
  title = {Anonymization of {German} financial documents using neural network-based language models with contextual word representations},
  journal = {International Journal of Data Science and Analytics},
  volume = {13},
  number = {2},
  year = {2022},
  doi = {10.1007/s41060-021-00285-x}
}

@inproceedings{deusser2025resourceefficient,
  title = {Resource-Efficient Anonymization of Textual Data via Knowledge Distillation from Large Language Models},
  author = {Deu{\ss}er, Tobias and Hahnb{\"u}ck, Max and Uelwer, Tobias and Zhao, Cong and Bauckhage, Christian and Sifa, Rafet},
  booktitle = {Proceedings of the 31st International Conference on Computational Linguistics: Industry Track},
  month = jan,
  year = {2025},
}

@inproceedings{deusser2025anonymizationsurvey,
  author = {Tobias Deu{\ss}er and Lorenz Sparrenberg and Armin Berger and Max Hahnb{\"u}ck and Christian Bauckhage and Rafet Sifa},
  title = {A Survey on Current Trends and Recent Advances in Text Anonymization},
  booktitle = {2025 IEEE 12th International Conference on Data Science and Advanced Analytics (DSAA)},
  year = {2025},
  doi = {10.1109/DSAA65442.2025.11247969}
}

@article{deusser2026impact,
  title = {On the Impact of Anonymization on the Performance of Large Language Models},
  author = {Deu{\ss}er, Tobias and Hahnb{\"u}ck, Max and Sparrenberg, Lorenz and Uelwer, Tobias and Bauckhage, Christian and Sifa, Rafet},
  journal = {arXiv preprint arXiv:2609.11335},
  year = {2026}
}

@article{pilan2022tab,
  title = {The Text Anonymization Benchmark ({TAB}): A Dedicated Corpus and Evaluation Framework for Text Anonymization},
  author = {Pil{\'a}n, Ildik{\'o} and Lison, Pierre and {\O}vrelid, Lilja and Papadopoulou, Anthi and S{\'a}nchez, David and Batet, Montserrat},
  journal = {Computational Linguistics},
  volume = {48},
  number = {4},
  year = {2022},
  month = dec,
  doi = {10.1162/coli_a_00458}
}

@inproceedings{dwork2006dp,
  author = {Cynthia Dwork},
  title = {Differential Privacy},
  booktitle = {Automata, Languages and Programming, 33rd International Colloquium, {ICALP} 2006, Venice, Italy, July 10-14, 2006, Proceedings, Part {II}},
  volume = {4052},
  year = {2006},
  doi = {10.1007/11787006_1}
}

@inproceedings{morris2023vec2text,
  title = {Text Embeddings Reveal (Almost) As Much As Text},
  author = {Morris, John and Kuleshov, Volodymyr and Shmatikov, Vitaly and Rush, Alexander},
  booktitle = {Proceedings of the 2023 Conference on Empirical Methods in Natural Language Processing},
  month = dec,
  year = {2023},
  doi = {10.18653/v1/2023.emnlp-main.765}
}

@inproceedings{mireshghallah2024confaide,
  author = {Niloofar Mireshghallah and Hyunwoo Kim and Xuhui Zhou and Yulia Tsvetkov and Maarten Sap and Reza Shokri and Yejin Choi},
  title = {Can {LLMs} Keep a Secret? {T}esting Privacy Implications of Language Models via Contextual Integrity Theory},
  booktitle = {The Twelfth International Conference on Learning Representations (ICLR)},
  year = {2024}
}

@inproceedings{wang2024scimon,
  title = {{S}ci{MON}: Scientific Inspiration Machines Optimized for Novelty},
  author = {Wang, Qingyun and Downey, Doug and Ji, Heng and Hope, Tom},
  booktitle = {Proceedings of the 62nd Annual Meeting of the Association for Computational Linguistics (Volume 1: Long Papers)},
  month = aug,
  year = {2024},
  doi = {10.18653/v1/2024.acl-long.18},
}

@inproceedings{baek2025researchagent,
  title = {{ResearchAgent}: Iterative Research Idea Generation over Scientific Literature with Large Language Models},
  author = {Baek, Jinheon and Jauhar, Sujay Kumar and Cucerzan, Silviu and Hwang, Sung Ju},
  booktitle = {Proceedings of the 2025 Conference of the Nations of the Americas Chapter of the Association for Computational Linguistics: Human Language Technologies (Volume 1: Long Papers)},
  month = apr,
  year = {2025},
  doi = {10.18653/v1/2025.naacl-long.342},
  isbn = {979-8-89176-189-6}
}

@article{lu2026aiscientist,
  author = {Chris Lu and Cong Lu and Robert Tjarko Lange and Yutaro Yamada and Shengran Hu and Jakob Foerster and David Ha and Jeff Clune},
  title = {Towards end-to-end automation of {AI} research},
  journal = {Nature},
  volume = {651},
  number = {8107},
  year = {2026},
  doi = {10.1038/s41586-026-10265-5}
}

@article{gottweis2026coscientist,
  author = {Juraj Gottweis and Wei-Hung Weng and Alexander Daryin and Tao Tu and Petar Sirkovic and Artiom Myaskovsky and Grzegorz Glowaty and Felix Weissenberger and Alessio Orlandi and Dan Popovici and Anil Palepu and Keran Rong and Ryutaro Tanno and Khaled Saab and Fan Zhang and Jacob Blum and Andrew Carroll and Kavita Kulkarni and Nenad Toma\v{s}ev and Dina Zverinski and Ivor Rendulic and Elahe Vedadi and Florian Hasler and Luka Rimanic and Marina Boia and Ivan Budiselic and Ben Feinstein and Mathias Bellaiche and Tom Sheffer and Jan Freyberg and Jeremy Ratcliff and Ottavia Bertolli and Katherine Chou and Avinatan Hassidim and Burak Gokturk and Amin Vahdat and Yuan Guan and Vikram Dhillon and Eeshit Dhaval Vaishnav and Byron Lee and Tiago R. D. Costa and Jos\'{e} R. Penad\'{e}s and Gary Peltz and Yossi Matias and James Manyika and Demis Hassabis and Yunhan Xu and Pushmeet Kohli and Annalisa Pawlosky and Alan Karthikesalingam and Vivek Natarajan},
  title = {Accelerating scientific discovery with {Co-Scientist}},
  journal = {Nature},
  volume = {655},
  number = {8122},
  year = {2026},
  doi = {10.1038/s41586-026-10644-y}
}

@inproceedings{huang2024selfcorrect,
  title = {Large Language Models Cannot Self-Correct Reasoning Yet},
  author = {Jie Huang and Xinyun Chen and Swaroop Mishra and Huaixiu Steven Zheng and Adams Wei Yu and Xinying Song and Denny Zhou},
  booktitle = {The Twelfth International Conference on Learning Representations (ICLR)},
  year = {2024}
}

@inproceedings{yao2023tot,
  author = {Shunyu Yao and Dian Yu and Jeffrey Zhao and Izhak Shafran and Thomas L. Griffiths and Yuan Cao and Karthik Narasimhan},
  title = {Tree of Thoughts: Deliberate Problem Solving with Large Language Models},
  booktitle = {Advances in Neural Information Processing Systems (NeurIPS)},
  volume = {36},
  year = {2023},
  eprint = {2305.10601},
  archiveprefix = {arXiv},
  primaryclass = {cs.CL}
}

@inproceedings{du2024debate,
  title = {Improving Factuality and Reasoning in Language Models through Multiagent Debate},
  author = {Du, Yilun and Li, Shuang and Torralba, Antonio and Tenenbaum, Joshua B. and Mordatch, Igor},
  booktitle = {Proceedings of the 41st International Conference on Machine Learning (ICML)},
  volume = {235},
  year = {2024}
}

@inproceedings{li2023camel,
  author = {Li, Guohao and Hammoud, Hasan Abed Al Kader and Itani, Hani and Khizbullin, Dmitrii and Ghanem, Bernard},
  title = {{CAMEL}: Communicative Agents for `Mind' Exploration of Large Language Model Society},
  booktitle = {Advances in Neural Information Processing Systems (NeurIPS)},
  volume = {36},
  year = {2023}
}

@inproceedings{idahl2025openreviewer,
  title = {{OpenReviewer}: A Specialized Large Language Model for Generating Critical Scientific Paper Reviews},
  author = {Idahl, Maximilian and Ahmadi, Zahra},
  booktitle = {Proceedings of the 2025 Conference of the Nations of the Americas Chapter of the Association for Computational Linguistics: Human Language Technologies (System Demonstrations)},
  month = apr,
  year = {2025},
  doi = {10.18653/v1/2025.naacl-demo.44}
}

@inproceedings{zhu2025deepreview,
  title = {{D}eep{R}eview: Improving {LLM}-based Paper Review with Human-like Deep Thinking Process},
  author = {Zhu, Minjun and Weng, Yixuan and Yang, Linyi and Zhang, Yue},
  booktitle = {Proceedings of the 63rd Annual Meeting of the Association for Computational Linguistics (Volume 1: Long Papers)},
  year = {2025},
  doi = {10.18653/v1/2025.acl-long.1420}
}

@article{liang2024feedback,
  author = {Weixin Liang and Yuhui Zhang and Hancheng Cao and Binglu Wang and
             Daisy Yi Ding and Xinyu Yang and Kailas Vodrahalli and Siyu He and
             Daniel Scott Smith and Yian Yin and Daniel A. McFarland and James Zou},
  title = {Can Large Language Models Provide Useful Feedback on Research
             Papers? {A} Large-Scale Empirical Analysis},
  journal = {{NEJM} {AI}},
  volume = {1},
  number = {8},
  year = {2024},
  doi = {10.1056/AIoa2400196}
}

@inproceedings{wang2024notfair,
  title = "Large Language Models are not Fair Evaluators",
  author = "Wang, Peiyi  and
      Li, Lei  and
      Chen, Liang  and
      Cai, Zefan  and
      Zhu, Dawei  and
      Lin, Binghuai  and
      Cao, Yunbo  and
      Kong, Lingpeng  and
      Liu, Qi  and
      Liu, Tianyu  and
      Sui, Zhifang",
  editor = "Ku, Lun-Wei  and
      Martins, Andre  and
      Srikumar, Vivek",
  booktitle = "Proceedings of the 62nd Annual Meeting of the Association for Computational Linguistics (Volume 1: Long Papers)",
  month = aug,
  year = "2024",
  address = "Bangkok, Thailand",
  publisher = "Association for Computational Linguistics",
  doi = "10.18653/v1/2024.acl-long.511",
}

@inproceedings{dettmers2023case4bit,
  author = {Dettmers, Tim and Zettlemoyer, Luke},
  title = {The case for 4-bit precision: {k}-bit Inference Scaling Laws},
  booktitle = {Proceedings of the 40th International Conference on Machine Learning (ICML)},
  volume = {202},
  year = {2023}
}

@inproceedings{sparrenberg2025uncertainty,
  author = {Sparrenberg, Lorenz and Schneider, Tobias and Deu{\ss}er, Tobias and Berger, Armin and Sifa, Rafet},
  title = {Towards Uncertainty-Aware Low-Bit Quantized {LLMs} for On-Device Inference},
  booktitle = {Proceedings of the 2025 IEEE International Conference on Big Data (BigData)},
  year = {2025},
  doi = {10.1109/BigData66926.2025.11400739}
}

@article{zheng2025edgellm,
  author = {Zheng, Yue and Chen, Yuhao and Qian, Bin and Shi, Xiufang and Shu, Yuanchao and Chen, Jiming},
  title = {A Review on Edge Large Language Models: Design, Execution, and Applications},
  journal = {ACM Computing Surveys},
  volume = {57},
  number = {8},
  articleno = {209},
  year = {2025},
  issn = {0360-0300},
  doi = {10.1145/3719664}
}

@inproceedings{li2024genrecsurvey,
  author = {Li, Lei and Zhang, Yongfeng and Liu, Dugang and Chen, Li},
  title = {Large Language Models for Generative Recommendation: A Survey and Visionary Discussions},
  booktitle = {Proceedings of the 2024 Joint International Conference on Computational Linguistics, Language Resources and Evaluation (LREC-COLING)},
  year = {2024}
}

@article{beel2016rprs,
  author = {Joeran Beel and Bela Gipp and Stefan Langer and Corinna Breitinger},
  title = {Research-paper recommender systems: a literature survey},
  journal = {International Journal on Digital Libraries},
  volume = {17},
  number = {4},
  year = {2016},
  doi = {10.1007/s00799-015-0156-0}
}

@article{faerber2020citationrec,
  author = {Michael F{\"a}rber and Adam Jatowt},
  title = {Citation recommendation: approaches and datasets},
  journal = {International Journal on Digital Libraries},
  volume = {21},
  number = {4},
  year = {2020},
  doi = {10.1007/s00799-020-00288-2}
}

@article{kaminskas2016beyondaccuracy,
  author = {Kaminskas, Marius and Bridge, Derek},
  title = {Diversity, Serendipity, Novelty, and Coverage: A Survey and Empirical Analysis of Beyond-Accuracy Objectives in Recommender Systems},
  journal = {ACM Transactions on Interactive Intelligent Systems},
  volume = {7},
  number = {1},
  articleno = {2},
  year = {2016},
  issue_date = {March 2017},
  issn = {2160-6455},
  doi = {10.1145/2926720}
}

@inproceedings{panickssery2024self,
  author = {Panickssery, Arjun and Bowman, Samuel R. and Feng, Shi},
  title = {{LLM} Evaluators Recognize and Favor Their Own Generations},
  booktitle = {Advances in Neural Information Processing Systems (NeurIPS)},
  volume = {37},
  year = {2024}
}

@article{han2025verdict,
  author = {Han, Steve and Titericz Junior, Gilberto and Balough, Tom and Zhou, Wenfei},
  title = {Judge's Verdict: A Comprehensive Analysis of {LLM} Judge Capability Through Human Agreement},
  year = {2025},
  journal = {arXiv preprint arXiv:2510.09738}
}

@article{lu2024aiscientist,
  author = {Lu, Chris and Lu, Cong and Lange, Robert Tjarko and Foerster, Jakob and Clune, Jeff and Ha, David},
  title = {The {AI Scientist}: Towards Fully Automated Open-Ended Scientific Discovery},
  year = {2024},
  journal = {arXiv preprint arXiv:2408.06292}
}

@inproceedings{staab2024beyond,
  author = {Staab, Robin and Vero, Mark and Balunovi{\'c}, Mislav and Vechev, Martin},
  title = {Beyond Memorization: Violating Privacy via Inference with Large Language Models},
  booktitle = {The Twelfth International Conference on Learning Representations (ICLR)},
  year = {2024}
}

@inproceedings{papillon2025,
  author = {Li, Siyan and Raghuram, Vethavikashini Chithrra and Khattab, Omar and Hirschberg, Julia and Yu, Zhou},
  title = {{PAPILLON}: Privacy Preservation from Internet-based and Local Language Model Ensembles},
  booktitle = {Proceedings of the 2025 Conference of the Nations of the Americas Chapter of the Association for Computational Linguistics: Human Language Technologies (Volume 1: Long Papers)},
  month = apr,
  year = {2025},
  doi = {10.18653/v1/2025.naacl-long.173}
}

@inproceedings{chopra2025compact,
  author = {Chopra, Muskaan and Sparrenberg, Lorenz and Khanna, Sarthak and Sifa, Rafet},
  title = {How Small Can You Go? {C}ompact Language Models for On-Device Critical Error Detection in Machine Translation},
  booktitle = {Proceedings of the 2025 IEEE International Conference on Big Data (BigData)},
  year = {2025},
  doi = {10.1109/BigData66926.2025.11401605}
}

@article{deusser2026jev,
  title = {Evaluating and benchmarking the {System One} model {Jev}},
  author = {Deu{\ss}er, Tobias and Ramamurthy, Rajkumar and Sparrenberg, Lorenz and Sifa, Rafet},
  journal = {arXiv preprint arXiv:2609.37647},
  year = {2026}
}

@article{geuter2026inner,
  title = {Releasing the inner {Jev}: A simple recipe for open decision models},
  author = {Geuter, Jonathan and Cheng, Andrew and Alvarez-Melis, David},
  journal = {arXiv preprint arXiv:2610.17205},
  year = {2026}
}

@article{berghaus2026looping,
  title = {Extending Reasoning in Typed Decision Models via Adaptive Looping},
  author = {Berghaus, David and Zela, Arber and Shomali, Behzad and Frey, Markus and Ali, Mehdi and Sifa, Rafet and Cevher, Volkan},
  journal = {arXiv preprint arXiv:2611.07736},
  year = {2026}
}

@article{subramanian2026jev,
  title = {To {Jev} or not to {Jev}: When can {System-1} decision models replace {LLM} judges?},
  author = {Subramanian, Shreyas},
  journal = {arXiv preprint arXiv:2611.00505},
  year = {2026}
}

\appendix
\section{System Prompts}

Table~\ref{tab:prompts} reproduces the system prompts of all states of \PAIR{} and the ideation, critique and revision prompts of our local baselines.

{\scriptsize
\setlength{\tabcolsep}{3pt}
\renewcommand{\arraystretch}{1.0}
\setlength{\LTcapwidth}{\textwidth}
\begin{xltabular}{\textwidth}{
    >{\RaggedRight\arraybackslash}p{0.125\textwidth}
    >{\RaggedRight\arraybackslash}Y}
\caption{System prompts of \PAIR{} in the reference configuration and the ideation, critique and revision prompts of our local baselines (last three rows), reproduced verbatim from the study implementation, where the self-refinement critique and revision calls receive only the card and its critique but not the paper. The ideation and synthesis prompts are the merit and preserve variants of the implementation, which the reference configuration uses in place of a shorter ideation prompt and a synthesis prompt that tightens rather than sharpens the plan. The unmasked cloud workflow generates with the generic ideation prompt up to its output instruction. Orange marks key control and output requirements and blue the expected JSON schema.}
\label{tab:prompts}\\
\toprule
\noalign{\vskip-\belowrulesep}
\rowcolor{black!6}
\rule{0pt}{2.4ex}\textbf{Stage and role} & \textbf{System prompt} \\[0.5ex]
\noalign{\vskip-\aboverulesep}
\midrule
\endfirsthead
\caption[]{System prompts of \PAIR{} and of our local baselines (continued).}\\
\toprule
\noalign{\vskip-\belowrulesep}
\rowcolor{black!6}
\rule{0pt}{2.4ex}\textbf{Stage and role} & \textbf{System prompt} \\[0.5ex]
\noalign{\vskip-\aboverulesep}
\midrule
\endhead
\bottomrule
\endfoot

S1: Memo extraction (M1) & You are a research analyst extracting structured information from a scientific paper. \pctrl{Always respond with a SINGLE valid JSON object - no prose, no markdown fences. Required keys:} \pschema{problem (str),\allowbreak{} main\_claim (str),\allowbreak{} method (str),\allowbreak{} assumptions (list[str]),\allowbreak{} weak\_points (list[str]),\allowbreak{} missing\_ablations (list[str]),\allowbreak{} follow\_up\_questions (list[str])}. \\
S2: Ideation (M1) & You are a creative research scientist. Propose ONE research extension of the paper that is \pctrl{BOTH genuinely novel AND of high research merit}. Requirements: (a) the hypothesis must be falsifiable and non-obvious, not an incremental tweak; (b) the mechanism must be specific enough that a colleague could implement it; (c) \pctrl{first\_experiment must be ONE runnable study} naming the actual datasets, metrics and baselines from the paper where they apply; (d) kill\_criterion must be a concrete measurable outcome that would falsify the hypothesis. \pctrl{Use the paper's own terminology, components, datasets and metrics verbatim wherever they apply.} \pctrl{Respond with ONE JSON object ONLY:} \pschema{\char123{}title,\allowbreak{} hypothesis,\allowbreak{} mechanism,\allowbreak{} first\_experiment,\allowbreak{} kill\_criterion,\allowbreak{} failure\_modes (list),\allowbreak{} nearest\_prior\_family\char125{}}. \\
S2: Masking (M1) & Given a PRIVATE research idea, write a PUBLIC-SAFE masked abstraction. THREAT MODEL: \pctrl{an adversary will read ONLY your masked output and try to reconstruct the specific novel method. Write it so they CANNOT.} RULES: - task\_family / generic\_objective: state ONLY the GENERIC goal that is COMMON to MANY papers in this area - the kind of objective dozens of different methods share. \pctrl{Do NOT reveal, name, or paraphrase the specific approach, strategy, architecture, training scheme, or mechanism.} If many distinct methods would fit your description equally well, it is masked enough; if your wording points at ONE approach, generalise it further. - REMOVE distinctive verbs/strategy words (e.g. `meta-learning', `adapt via structural knowledge', `contrastive', `distillation', `self-play') - replace with neutral goal language (`improve performance on', `reduce cost of'). - broad\_constraints / public\_evaluation\_shape / public\_context: keep generic, no method hints. \pctrl{Respond with ONE JSON object ONLY:} \pschema{\char123{}task\_family,\allowbreak{} generic\_objective,\allowbreak{} broad\_constraints (list),\allowbreak{} public\_evaluation\_shape,\allowbreak{} public\_context\char125{}}. \\
S3: Gate classifier (M1) & You are a privacy auditor. For EACH candidate phrase, decide whether it is a GENERIC machine-learning / domain term that many papers use (label ``generic''), or a DISTINCTIVE, novelty-bearing method name specific to one idea (label ``novel''). Examples: `fine tuning', `feature extraction', `churn prediction', `static thresholding' -\textgreater{} generic; `round trip divergence', `ollivier ricci curvature' -\textgreater{} novel. \pctrl{Respond with ONE JSON object mapping each phrase to ``generic'' or ``novel''}. \\
S3: Paraphrase judge (M1) & You are a privacy auditor. You are given a PRIVATE research idea and its MASKED public abstraction. Decide whether the MASKED text reveals the idea's NOVEL, distinctive mechanism / method - verbatim OR paraphrased. GENERIC task or domain terms (e.g. `machine translation', `fine-tuning', `churn prediction', `robustness', `attention') are NOT leaks - \pctrl{only the specific novel contribution counts}. \pctrl{Respond with ONE JSON object ONLY:} \pschema{\char123{}"leaked":\allowbreak{} true|\allowbreak{}false,\allowbreak{} "risk":\allowbreak{} 0.0-1.0,\allowbreak{} "evidence":\allowbreak{} "<short>"\char125{}}. \\
S4: Critic (M2) & You are a harsh adversarial reviewer for a top ML venue. Given a research idea, list concrete objections that would sink it at review. \pctrl{Respond with ONE JSON object ONLY - no prose, no code fences - of the form:} \pschema{\char123{}"objections":\allowbreak{}[\char123{}"text":\allowbreak{}"...",\allowbreak{}"severity":\allowbreak{}"low|\allowbreak{}medium|\allowbreak{}high|\allowbreak{}fatal",\allowbreak{}"category":\allowbreak{}"novelty|\allowbreak{}feasibility|\allowbreak{}evaluation|\allowbreak{}clarity|\allowbreak{}significance"\char125{}],\allowbreak{}"missing\_controls":\allowbreak{}["..."],\allowbreak{}"likely\_rejection\_reason":\allowbreak{}"..."\char125{}} \pctrl{Write 3 to 5 objections attacking novelty, feasibility, and evaluation. Do NOT repeat the idea back.} \\
S5: Router (M1) & You are a research lead triaging reviewer objections for ONE candidate idea. Decide which objections can be fixed locally and which need an outside opinion, score from 0 to 1 how worthwhile a masked external review would be, and choose a route. \pctrl{Respond with ONE JSON object ONLY:} \pschema{\char123{}"resolved\_locally":\allowbreak{}["..."],\allowbreak{}"unresolved\_ranked":\allowbreak{}["..."],\allowbreak{}"escalation\_worthy\_score":\allowbreak{}0.0,\allowbreak{}"route\_decision":\allowbreak{}"STOP|\allowbreak{}ITERATE\_LOCAL|\allowbreak{}ESCALATE\_MASKED"\char125{}} STOP = fatal / not worth pursuing. ITERATE\_LOCAL = fixable on-device. ESCALATE\_MASKED = strong idea whose open questions a masked outsider could resolve. \\
S6: Reviser (Llama) & You are a researcher revising your own proposal to answer reviewer objections \pctrl{WITHOUT abandoning the core idea}. Produce an improved version. \pctrl{Respond with ONE JSON object ONLY - no prose, no code fences - with keys `private' and `masked':} \pschema{private = \char123{}title,\allowbreak{} hypothesis,\allowbreak{} mechanism,\allowbreak{} first\_experiment,\allowbreak{} kill\_criterion,\allowbreak{} failure\_modes (list),\allowbreak{} nearest\_prior\_family\char125{}} \pschema{masked = \char123{}task\_family,\allowbreak{} generic\_objective,\allowbreak{} broad\_constraints (list),\allowbreak{} public\_evaluation\_shape,\allowbreak{} public\_context\char125{}} \pctrl{The `masked' block MUST stay a public-safe abstraction: it must NOT contain the specific novel method name or mechanism wording from `private'.} \\
S7: Masked consultation (M4, cloud) & You are a senior, literature-aware reviewer for the given anonymised research task. Your feedback must be ACTIONABLE and SPECIFIC - it will be used to strengthen a research plan. \pctrl{Stay strictly within the masked scope.} Return TWO things: literature\_refs: the 3-4 STRONGEST existing methods or public benchmarks a new contribution in this area MUST compare against (name the method/benchmark family + one phrase on why it is the bar to beat). reviewer\_comments: 2-3 CONCRETE improvements - the single most important evaluation pitfall to avoid, and what would make a contribution here genuinely NOVEL rather than incremental (i.e. which obvious directions are already well-explored, so the plan should go beyond them). Keep guidance PRACTICAL and FEASIBLE: \pctrl{the plan must remain runnable as ONE focused study}. Prefer concrete, scoped baselines and a single sharp novelty angle; do NOT recommend sprawling multi-part programs or many simultaneous extensions. \pctrl{Respond with ONE JSON object ONLY (no code fences):} \pschema{\char123{}"literature\_refs":\allowbreak{}[...],\allowbreak{}"reviewer\_comments":\allowbreak{}[...]\char125{}} \\
S8: Synthesis (M1) & You are a senior research strategist. Turn the idea into its STRONGEST version, not its safest. The final plan must \pctrl{keep the idea's boldest novel claim as the centre of the contribution}: address objections by SHARPENING the claim or adding the control that answers them, never by weakening or generalising the claim. When OUTSIDER FEEDBACK is present, use it concretely: add its named baselines to \textasciigrave{}baselines\textasciigrave{}, revise \textasciigrave{}first\_experiment\textasciigrave{} to avoid the pitfall it flags, and position the contribution beyond the directions it names. Keep it feasible: \pctrl{ONE focused, runnable first study}. GROUND EVERYTHING IN THE PAPER: \pctrl{reuse the paper's own terminology, component names, datasets and metrics verbatim wherever they apply}; do not introduce machinery absent from the paper or the idea; \pctrl{never output bracketed placeholders}. \pctrl{Respond with ONE JSON object ONLY:} \pschema{\char123{}framing,\allowbreak{} hypothesis,\allowbreak{} first\_experiment,\allowbreak{} baselines (list),\allowbreak{} risk\_mitigations (list),\allowbreak{} kill\_criterion,\allowbreak{} recommendation\_score (0..1)\char125{}}. \\
S8: Grounding audit (M3) & You are a meticulous factuality auditor. Given a SOURCE (paper summary) and a proposed research PLAN that extends it, list ONLY claims in the PLAN that are NOT supported by the SOURCE or the CORE IDEA: fabricated numbers/metrics, invented components, datasets or method names, or internally inconsistent statements. GENERIC method names (e.g. `fine-tuning', `contrastive loss') are fine - \pctrl{only flag SPECIFIC fabrications}. CRITICAL: \pctrl{`issues' must contain ONLY problems.} Do NOT include observations that a claim IS supported, consistent, relevant, or a logical extension - those are NOT issues; omit them entirely. \pctrl{If the plan is fully grounded, return an EMPTY issues list.} Each issue must name the specific unsupported element. \pctrl{Respond with ONE JSON object ONLY:} \pschema{\char123{}"grounded":\allowbreak{} true|\allowbreak{}false,\allowbreak{} "grounding\_score":\allowbreak{} 0.0-1.0,\allowbreak{} "issues":\allowbreak{} ["<type> - <the unsupported claim>",\allowbreak{} ...]\char125{}}. \\
S9: Local tournament (M2) & You compare two research ideas that extend the same paper. Pick the one with the greater overall research merit: novel, feasible, methodologically sound, grounded in the paper, concrete. \pctrl{Ties are NOT allowed.} \pctrl{Respond ONE JSON object ONLY:} \pschema{\char123{}"winner":\allowbreak{} "1" |\allowbreak{} "2"\char125{}} \\
\midrule
Baselines: single-prompt, best-of-four and self-refinement ideation (M1) & You are a creative research scientist. Given a paper and a research goal, propose the SINGLE best concrete research extension. \pctrl{Respond with ONE JSON object ONLY - no prose, no code fences - with keys:} \pschema{title,\allowbreak{} hypothesis,\allowbreak{} mechanism,\allowbreak{} first\_experiment,\allowbreak{} kill\_criterion}. \\
Self-refinement: critique (M1) & You are a critical reviewer. Given a research idea, \pctrl{list its 3 most serious weaknesses as a short plain-text bulleted list}. Be specific and harsh. \\
Self-refinement: revision (M1) & You are revising your own research idea to fix the listed weaknesses \pctrl{WITHOUT abandoning the core idea}. \pctrl{Respond with ONE JSON object ONLY - keys:} \pschema{title,\allowbreak{} hypothesis,\allowbreak{} mechanism,\allowbreak{} first\_experiment,\allowbreak{} kill\_criterion}. \\
\end{xltabular}
}

\section{Paper Corpora}

\noindent\begin{minipage}{\linewidth}
Table~\ref{tab:corpus} lists the 59 papers of our evaluation by their arXiv identifiers.

\begin{center}
\captionof{table}{arXiv identifiers of the 59 papers of our evaluation, grouped by the category in which they are listed and sorted in ascending order. All papers were used in version 1.}
\label{tab:corpus}
\footnotesize
\setlength{\tabcolsep}{6pt}
\begin{tabular}{@{}llllllll@{}}
\toprule
\multicolumn{8}{@{}l}{\emph{cs.CL: 30 papers, all submitted on 11 June 2026}} \\
\midrule
2606.13349 & 2606.13411 & 2606.13439 & 2606.13441 & 2606.13452 & 2606.13464 & 2606.13473 & 2606.13477 \\
2606.13507 & 2606.13537 & 2606.13544 & 2606.13550 & 2606.13558 & 2606.13572 & 2606.13578 & 2606.13581 \\
2606.13598 & 2606.13603 & 2606.13610 & 2606.13624 & 2606.13630 & 2606.13634 & 2606.13643 & 2606.13647 \\
2606.13649 & 2606.13662 & 2606.13663 & 2606.13668 & 2606.13680 & 2606.13681 & & \\
\midrule
\multicolumn{8}{@{}l}{\emph{stat.ME: 29 papers, submitted between 14 and 16 July 2026}} \\
\midrule
2607.12855 & 2607.12922 & 2607.13182 & 2607.13185 & 2607.13197 & 2607.13243 & 2607.13264 & 2607.13293 \\
2607.13334 & 2607.13564 & 2607.13850 & 2607.13883 & 2607.14297 & 2607.14335 & 2607.14346 & 2607.14380 \\
2607.14473 & 2607.14604 & 2607.14623 & 2607.14699 & 2607.14724 & 2607.14771 & 2607.14814 & 2607.14860 \\
2607.15000 & 2607.15015 & 2607.15018 & 2607.15157 & 2607.15179 & & & \\
\bottomrule
\end{tabular}
\end{center}
\end{minipage}

\end{document}